\documentclass[pdflatex,sn-nature]{sn-jnl}

\usepackage{graphicx}%
\usepackage{multirow}%
\usepackage{amsmath,amssymb,amsfonts}%
\usepackage{amsthm}%
\usepackage{mathrsfs}%
\usepackage[title]{appendix}%
\usepackage{xcolor}%
\usepackage{textcomp}%
\usepackage{manyfoot}%
\usepackage{booktabs}%
\usepackage{listings}%
\usepackage{float}
\usepackage{xr-hyper}
\makeatletter
\newcommand*{\addFileDependency}[1]{%
  \typeout{(#1)}\@addtofilelist{#1}%
  \IfFileExists{#1}{}{\typeout{No file #1.}}}
\makeatother
\newcommand*{\myexternaldocument}[1]{%
  \externaldocument[][nocite]{#1}%
  \addFileDependency{#1.tex}\addFileDependency{#1.aux}}
\myexternaldocument{Supplementary}

\theoremstyle{thmstyleone}%
\theoremstyle{thmstyletwo}%

\theoremstyle{thmstylethree}%

\begin{document}

\title[Article Title]{From image shape to photon counts: efficient adaptive optics across fluorescence microscopy}



\author[1]{\fnm{Julián  G.} \sur{Maloberti}}\email{julian.maloberti@i-med.ac.at}
\equalcont{These authors contributed equally to this work.}
\author[1]{\fnm{Eva} \sur{Ernst}}\email{eva.ernst@i-med.ac.at}
\equalcont{These authors contributed equally to this work.}
\author[2]{\fnm{Anna} \sur{Gaugutz}}\email{anna.gaugutz@tuwien.ac.at}
\author[3]{\fnm{Elisa} \sur{Gabassi}\email{Elisa.Gabassi@uibk.ac.at}}
%
\author*[1]{\fnm{Simon} \sur{Moser}}\email{simon.moser@i-med.ac.at}
\author[3]{\fnm{Frank} \sur{Edenhofer}\email{Frank.Edenhofer@uibk.ac.at}}
\author[1]{\fnm{Monika} \sur{Ritsch-Marte}}\email{monika.ritsch-marte@i-med.ac.at}
\author[2]{\fnm{Gerhard J.} \sur{Schütz}}\email{gerhard.schuetz@tuwien.ac.at}
\author[1]{\fnm{Alexander} \sur{Jesacher}}\email{alexander.jesacher@i-med.ac.at}
\affil[1]{\orgdiv{Institute of Biomedical Physics}, \orgname{Medical University of Innsbruck}, \orgaddress{\street{Müllerstraße 44}, \city{Innsbruck}, \postcode{6020}, \state{Tirol}, \country{Austria}}}

\affil[2]{\orgdiv{Institute of Applied Physics}, \orgname{TU Wien}, \orgaddress{\street{Lehargasse 6}, \city{Vienna}, \postcode{1060}, \state{Vienna}, \country{Austria}}}

\affil[3]{\orgdiv{Institute of Molecular Biology \& CMBI}, \orgname{University of Innsbruck}, \orgaddress{\street{Technikerstraße 25}, \city{Innsbruck}, \postcode{6020}, \state{Tirol}, \country{Austria}}}



\abstract{
Adaptive optics can extend high-resolution fluorescence microscopy deep into aberrating tissue. While wavefront-shaping hardware has matured, fast and robust wavefront sensing remains a key challenge, compounded by the diversity of microscopy modalities and their underlying image-formation physics.
Here we approach indirect wavefront sensing from the perspective of Fisher information, explicitly accounting for nonlinear excitation. We show that the aberration information contained in an image separates exactly into two contributions: one carried by the spatial distribution of photons, the image \textit{shape}, and one carried by the total photon \textit{count}. The order of the excitation nonlinearity plays a major role in which contribution dominates, and with it the optimal sensing strategy.
In single-molecule localization microscopy, the information resides almost entirely in the shape of individual molecule images. We therefore use model-based phase diversity, which retrieves aberrations from about ten single-molecule images recorded with optimised phase biases, more than two orders of magnitude fewer than an established modal approach requires.
In three-photon microscopy, by contrast, much of the information is carried by the photon count. Here we dispense with image acquisition altogether and instead maximise signal flux by collecting the fluorescence from multiple simultaneously excited foci, thereby accelerating the measurement.
We validate both strategies in simulations and experiments.
}



\maketitle

\section{Introduction}\label{sec:introduction}

Fluorescence microscopy combines molecular specificity with subcellular resolution and has become indispensable in biomedical research. Its use is expanding from cultured cells and thin tissue sections to complex three-dimensional living specimens, including organoids, spheroids, and intact organisms. In such samples, spatial variations in refractive index distort the optical wavefront, degrading resolution, contrast, and ultimately imaging depth. Adaptive optics (AO), which estimates and compensates for these aberrations using dynamic wavefront-shaping devices, provides a powerful means of mitigating these effects~\cite{booth2014adaptive,ji2017adaptive}. Originally developed for astronomy, AO has been increasingly adopted in microscopy since the early 2000s~\cite{booth2002adaptive}. The requirements of microscopic imaging, however, differ substantially from those encountered in astronomy, particularly with respect to object structure, background and image-formation physics. Furthermore, fluorescence microscopy encompasses widely different modalities, ranging from imaging individual molecules~\cite{lelek2021} to deep-tissue imaging via nonlinear point-scanning microscopy~\cite{denk1990two,helmchen2005deep,horton2013vivo}. The manner in which aberrations are encoded in the detected signal — and therefore the optimal strategy for estimating them — can consequently differ markedly between modalities. Accordingly, AO strategies have been developed for specific types of microscopy that account for their particular needs.
A notable difference to AO in astronomy is that \textit{direct wavefront sensing}, e.g. using a Shack--Hartmann or pyramid wavefront sensor, is less common in microscopy and largely restricted to situations where suitable guide stars are available, either in the form of point sources~\cite{azucena2010wavefront} or a nonlinear excitation focus~\cite{wang2014rapid,wang2015direct,liu2019direct}. Instead, a strategy known as \textit{indirect wavefront sensing} (IWS), also termed \textit{sensorless AO}, is more common. It consists of actively disturbing the wavefront a number of times in controlled ways via a wavefront-shaping device and estimating the aberrations from the resulting test measurements (images or integrated signals). Our work presented here hence focuses on indirect wavefront sensing.  

Existing indirect schemes span a broad design space, which can be classified by how much of each test measurement enters the estimate. Methods that make use of the full image encompass model-based phase diversity~\cite{gonsalves1979wavefront,gonsalves1982phase,paxman1992joint,mugnier2006phase} and neural networks trained to map images to aberrations~\cite{ZhangDeepL2023,hu2023universal}.
Other widely used schemes record one image per wavefront disturbance ('bias'), and reduce it to a scalar metric which quantifies sharpness or the total intensity, which is then used to guide an iterative optimization. This strategy has been employed in Single Molecule Localization Microscopy (SMLM)~\cite{izeddin2012psf,burke2015adaptive,tehrani2017adaptive,mlodzianoski2018active,Siemons2021REALM} and in multiphoton microscopy~\cite{debarre2009image,olivier2009dynamic,jesacher2009adaptive,streich2021high,sinefeld2022three}. Some multiphoton AO schemes dispense with recording images altogether. These include modal or zonal methods that record the integrated fluorescence for each bias~\cite{sinefeld2015adaptive,rodriguez2021adaptive,rodriguez2024adaptive,atilgan2025hierarchical,hu2026depth}. They also include interferometric methods that infer the phase of pupil segments or modes from intensity variations at a single focus~\cite{tang2012superpenetration,papadopoulos2017scattering,may2021fast,qin2022deep}. Such image-free schemes are particularly attractive in three-photon microscopy, where the small absorption cross sections push acquisition times to the order of seconds per image. Each approach, from including the whole image to merely recording signal fluctuations, has proven useful, but the choice for a particular strategy is seldom based on information-theoretic considerations. Consequently, it often remains unclear which wavefront-sensing strategy is optimal for a given modality.

Wavefront estimation is fundamentally a parameter-estimation problem and can therefore be analyzed and optimized using information-theoretical tools such as the Fisher information and the Cramér–Rao lower bound. These tools have been applied extensively to wavefront sensing in astronomy~\cite{lee1999cramer,plantet2015revisiting,barrett2007maximum} and to other areas of optical imaging~\cite{bouchet2021maximum,wei2020cramer}. They are also widely used in single-molecule imaging to quantify achievable localization precision and its dependence on optical aberrations~\cite{fang2024measurement, zelger2021three}. Their use for designing wavefront-sensing measurements in fluorescence microscopy, however, has remained comparatively limited. Recent examples include analyses of the precision of aberration estimation from single-emitter images and Fisher-information-guided optimization of sensorless AO measurements in multiphoton microscopy~\cite{fang2024measurement,zhang2025information}.
In particular, a general understanding of how much aberration information resides in spatial photon distributions versus total fluorescence counts is still missing.

We show that the Fisher information carried by a set of aberration-biased test images separates into two contributions: one from the image shape, i.e., the spatial distribution of detected photons, and one from the total photon count. Which contribution dominates depends on the image-formation physics and determines the optimal measurement strategy. In linear widefield imaging, phase aberrations only redistribute photons, so information resides predominantly in the image shape and a few biased images may be already sufficient to retrieve even a complex aberration pattern. In three-photon excitation, by contrast, much of the information is carried by the photon count of the fluorescence signal, which is sensitive mainly to the applied bias mode. Sequential schemes that maximize a scalar metric are therefore well matched to three-photon microscopy. 

Building on this, we develop two complementary wavefront-sensing schemes, each tailored to where the information resides. For SMLM, we implement model-based phase diversity (PD) using a Levenberg--Marquardt optimization algorithm that is based on maximum-likelihood estimation (MLE) and jointly estimates aberrations and molecule positions. In simulations, it retrieves the aberrations with two orders of magnitude fewer images than the metric-based state of the art. Experimentally, combined with a transmissive optofluidic deformable phase plate, it corrects strong aberrations that otherwise preclude SMLM, enabling 3D reconstruction of nuclear pore complexes. 
For three-photon microscopy, we introduce an image-free multi-focus scheme that records only the integrated fluorescence for each bias aberration, which increases the signal while keeping the peak intensity per focus moderate. Using a high-resolution MEMS phase light modulator, we correct 18 aberration modes in 1.5\,s in human brain organoids at depths up to 210\,\textmu m, increasing the signal up to twofold. More generally, our framework provides a principled basis for designing wavefront-sensing across fluorescence microscopy modalities.

\section{Results}
\label{sec:Results}

\subsection{Aberration information in linear and nonlinear imaging}

\begin{figure}[h]
    \centering
    \includegraphics[width=\linewidth]{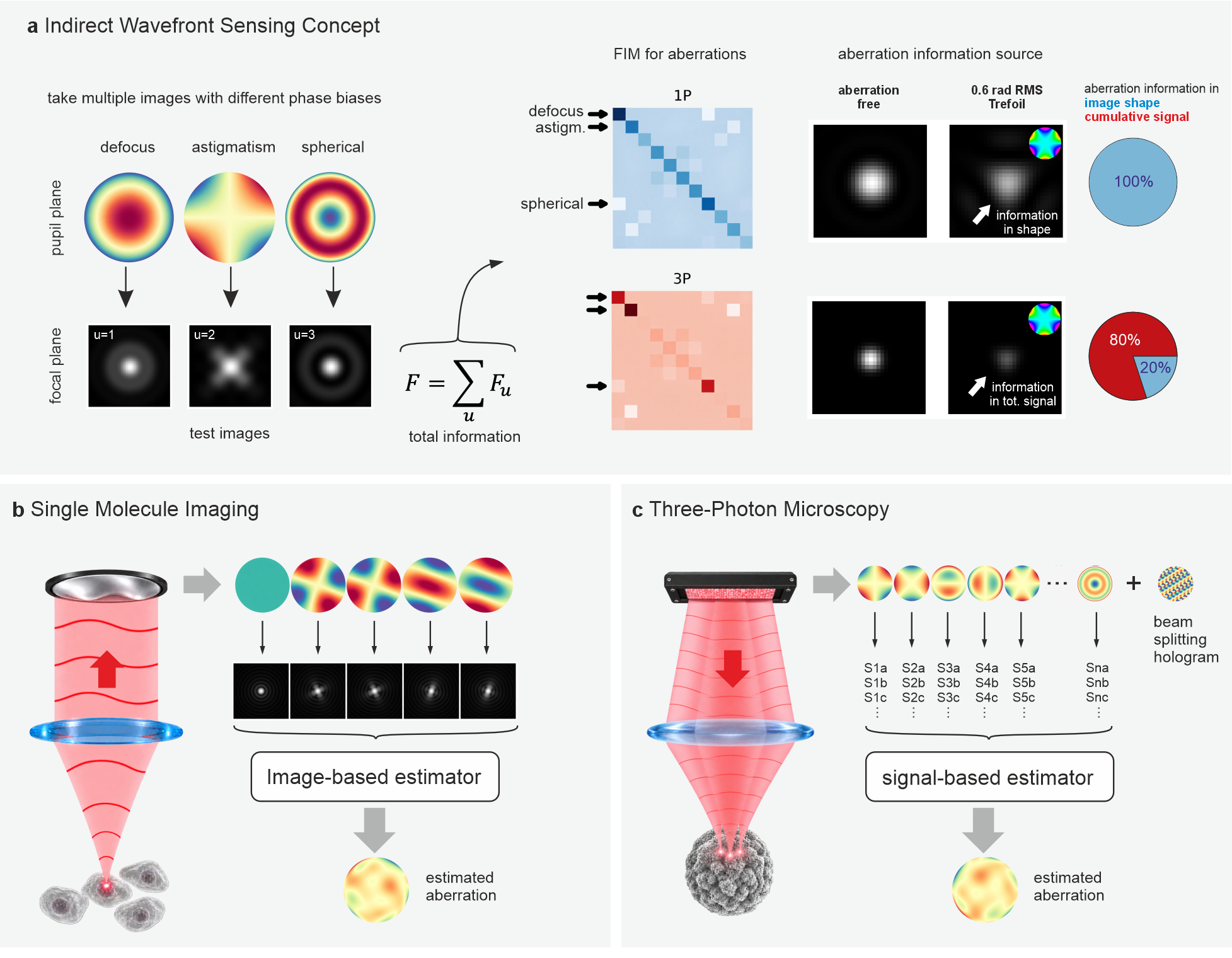}
    \caption{\textbf{Indirect wavefront sensing (IWS) for different microscopy techniques.} \textbf{a} Concept: The wavefront in the objective pupil is sequentially modified by adding different bias phases, here in the form of Zernike defocus, astigmatism and spherical aberration. The local aberration information contained in the respective images can be quantified by the Fisher information matrix $F$. The matrices on the right visualize the information for the demonstrated case for linear (1P) and three-photon (3P) imaging. While for linear imaging the three test images provide information on all shown Zernike modes, the nonlinearity restricts the sensitivity predominantly to the probed modes. This is a direct consequence of the information being predominantly contained in the total signal count rather than the shape of the test images. Our finding motivates different IWS strategies for 1P and 3P imaging, which are visualized in \textbf{b} and \textbf{c}. \textbf{b} In single-molecule imaging, we apply only a few optimally chosen test phases and retrieve a large set of aberration coefficients from the full image information by model-based optimization. \textbf{c} In three-photon microscopy, we test each mode separately (multiple times with different bias amplitudes), but refrain from taking full images in order to minimize the measurement time. Instead, we add a beam-splitting hologram to each test mode, which increases the signal per measurement while limiting the peak intensity in each focus.}
    \label{fig:intro}
\end{figure}
Figure~\ref{fig:intro}\textbf{a} illustrates the aberration measurement principle. It is common to model phase aberrations in the objective pupil using a modal expansion, $\Phi = \sum_k a_k X_k$, where $X_k$ are orthogonal pupil modes, such as for instance Zernike modes, and the unknown coefficients are described by the vector $\boldsymbol{a}$. To estimate these coefficients, we acquire a series of images with different known bias phase functions applied to the pupil. Let $I_i^u(\boldsymbol{a})$ denote the expected number of detected photons in pixel $i$ of image $u$, including any modeled background.
For Poisson-distributed pixel counts, the Fisher information matrix (FIM) with respect to the aberration coefficients can be written as~\cite{kay1993fundamentals,chao2016fisher}
\begin{equation}
\mathrm{F}^u_{mn}
=
\sum_i
\frac{1}{I_i^u(\boldsymbol{a})}
\frac{\partial I_i^u(\boldsymbol{a})}{\partial a_m}
\frac{\partial I_i^u(\boldsymbol{a})}{\partial a_n}
= \mathrm{F}^{u,\mathrm{shape}}_{mn} + \mathrm{F}^{u,\mathrm{count}}_{mn}.
\label{eq:FIM}
\end{equation}
As we show in Supplementary Note~\ref{SI-sec:FIM}, the FIM separates exactly into two contributions: $\mathrm{F}^{u,\mathrm{shape}}$ quantifies the information carried by the spatial distribution of the detected photons, i.e.\ the image \emph{shape}, and $\mathrm{F}^{u,\mathrm{count}}$ the information carried by the total photon \emph{count} of the image.

For statistically independent images, the information adds, giving the total FIM $F=\sum_u F^u$. The matrices in Fig.~\ref{fig:intro}\textbf{a} show the total FIMs for the three exemplary bias images illustrated on the left, evaluated for 11 aberration coefficients corresponding to Zernike modes $Z_4$ through $Z_{14}$.
A nonsingular FIM indicates local identifiability of the aberration coefficients~\cite{rothenberg1971identification}. Its inverse provides the Cramér–Rao lower bound and thus the best achievable estimation precision for unbiased estimators~\cite{kay1993fundamentals}.
An approximately diagonal FIM indicates weak local coupling between the aberration parameters in the chosen modal basis, while the magnitudes of its diagonal elements determine the corresponding sensitivity.

The FIMs in Fig.~\ref{fig:intro}\textbf{a} show that for linear excitation, the three biased images provide sensitivity to all eleven modes, whereas for three-photon excitation the sensitivity is largely confined to the probed modes. This mode specificity reflects how the aberration information is distributed: for three-photon excitation, a large fraction of it is contained in how much the total signal drops for each biased image, that is a single number per image (Supplementary Notes~\ref{SI-sec:FIM} and~\ref{SI-sec:FI_count_shape}). A bias in one mode makes it sensitive mainly to that same mode, as long as the modes do not couple strongly in the signal metric. 
Conversely, for linear imaging phase aberrations hardly cause a signal drop. Aberrations are therefore encoded in how the photons are spatially distributed.

This insight has important consequences with regard to the design of optimal aberration sensing strategies: For single molecule microscopy and tracking,
an efficient strategy is phase-diversity-based wavefront sensing informed by relatively few aberration-biased images (see Fig.~\ref{fig:intro}\textbf{b}). For nonlinear microscopy, our findings suggest another route: To maximize the information per measurement time, we refrain from acquiring full images and instead record a single integrated signal value per bias phase. To increase the signal flux without raising the peak intensity, and thus the risk of sample damage and photobleaching, we distribute the excitation power over multiple foci by diffractive beam splitting, with each focus carrying the same phase bias (see Fig.~\ref{fig:intro}\textbf{c}).

In the following sections, we demonstrate the effectiveness of our FI-based approach for both imaging modalities and compare it to state-of-the-art techniques. 

\subsection{Phase diversity based wavefront sensing in single molecule imaging}

\begin{figure}[H]
 \centering
        \includegraphics[width=1\textwidth]{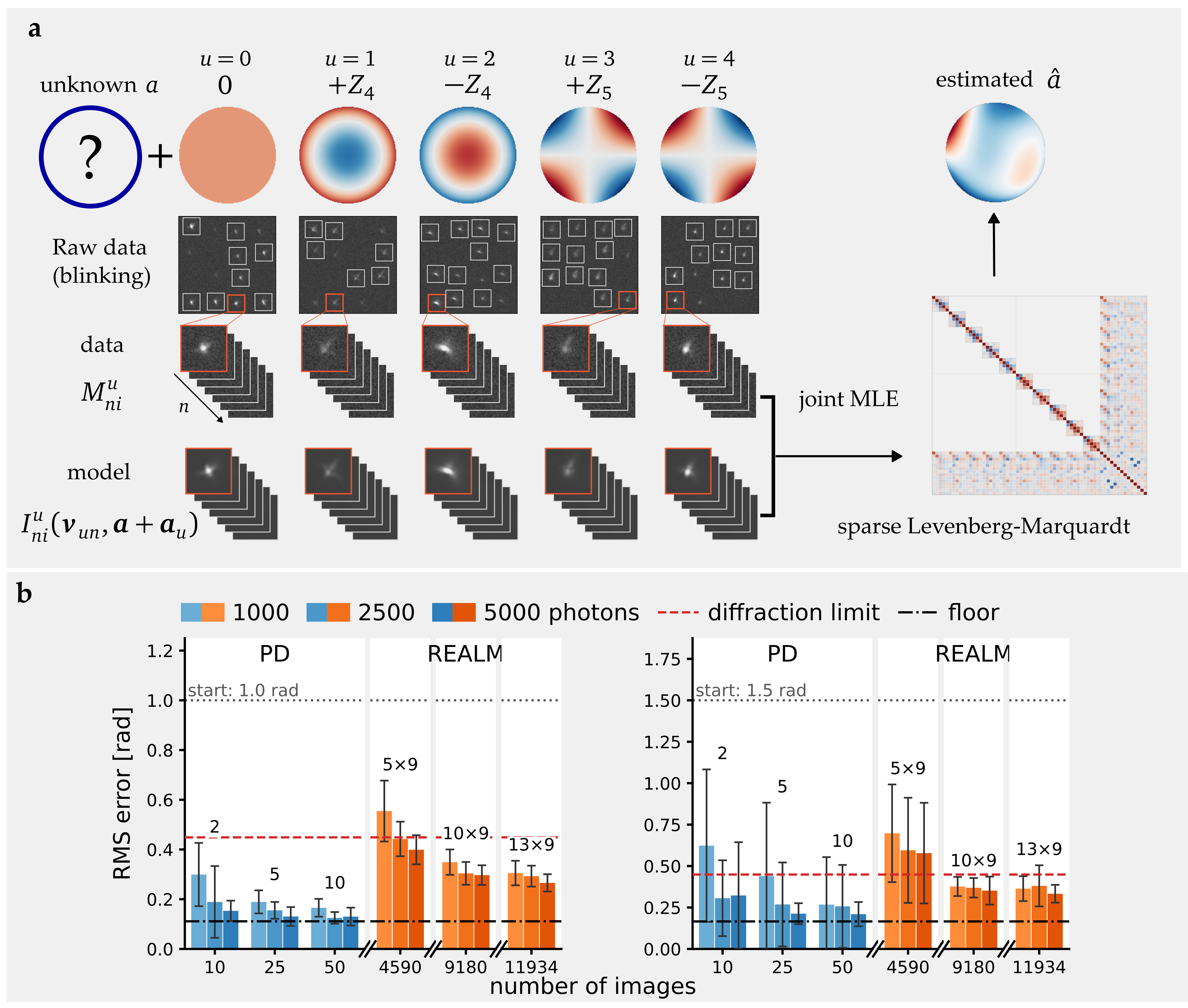}

\caption{\textbf{Phase diversity-based wavefront sensing for SMLM.}
\textbf{a} Individual molecules recorded with defocus and astigmatic biases ($\pm$ 1 rad) are used to identify the wavefront through a maximum likelihood estimation in the form of a sparsity-exploiting Levenberg-Marquardt algorithm that jointly retrieves positions of individual molecules as well as global aberrations. \textbf{b} To benchmark the proposed phase diversity approach we compare its performance to REALM~\cite{Siemons2021REALM}. We generate synthetic SMLM data from a 3D helical structure of eight molecules (radius 80\,nm, axial extent 350\,nm). The plots show the remaining phase aberration (RMS) as a function of the number of images for two aberration magnitudes (1.0 and 1.5\,rad RMS) with a constant background of 20 photons/pixel. Aberrations are random linear combinations of Zernike modes Noll\,5--45, of which 5--21 are corrected. Bars show the mean $\pm$ SD over 30 independent runs with the number of images used for each bias. For PD the bar groups represent the remaining error for which images at 5 different phase biases with 2, 5 and 10 images per bias have been taken. For REALM, each bar group represents the remaining aberration after 6 iterations. The red line shows the diffraction limit given by the Maréchal criterion, while the black line gives the best average correction obtainable for the respective setting.
}
\label{fig:simulations}
\end{figure}

Our Fisher information analysis implies that, in linear fluorescence imaging, a few aberration-biased test images suffice to retrieve complex pupil aberrations. Single-molecule localization microscopy (SMLM) is particularly well suited to exploit this. Its images consist of isolated point emitters, which have a flat spatial-frequency spectrum. Assuming freely rotating dye molecules, whose dipole orientation averages out during the fluorescence lifetime~\cite{backlund2014role, stallinga2015effect}, the object is known up to the emitter positions. This removes the unknown-object problem that limits phase diversity (PD) in conventional applications. The emitter positions, however, must be estimated together with the aberrations, and this constrains the choice of phase biases. To recover axial positions uniquely, every bias must render the point spread function sufficiently axially asymmetric. To jointly retrieve the positions of individual molecules and the global aberrations we utilize MLE implemented as a Levenberg-Marquardt optimization algorithm that is tailored to exploit the sparsity due to the independence of the individual emitters (see Fig.~\ref{fig:simulations}\textbf{a} and Materials and Methods).

We benchmark our PD protocol against an indirect modal wavefront sensing strategy (REALM), which relies on maximizing a specific sharpness metric~\cite{Siemons2021REALM}, see Fig.~\ref{fig:simulations}\textbf{b}. REALM is based on previously published AO techniques of similar kind and represents an optimized implementation thereof. We performed numerical simulations spanning a range of aberration magnitudes and signal-to-background ratios (SBR). Both methods are evaluated on synthetic SMLM data from an artificial 3D helical structure. The simulated helix has a radius of 80\,nm and stretches axially from the coverslip surface to $z = 350$\,nm. It is composed of eight equally spaced molecules with an axial separation of 50\,nm. The sample is assumed to be immersed in water and directly resting on a glass coverslip. The objective nominal focal plane is set to be $300$\,nm above the coverslip interface.
Random aberrations with RMS amplitudes of 1.0 and 1.5\,rad were generated as linear combinations of the 41 Zernike modes Noll\,5--45 with progressively halved magnitude for increasing radial order, of which the first 17 (Noll 5--21) are corrected. 
This reflects an often met practical situation where the actual aberration space is larger than the correction space. 
Thus, by only correcting the reduced set (Noll 5--21) the best attainable correction is around a floor of 0.11 rad (1.0 RMS starting) and 0.17 rad (1.5 RMS starting). The simulations are performed for different SBRs, for which the mean collected photon numbers per fluorescent molecule are assumed to be 1000, 2500 and 5000 photons at a constant background level of 20 photons per pixel.
For the PD approach our FIM based analysis suggests that Zernike defocus ($Z_4$) and astigmatism ($Z_5$), each applied with a magnitude of 1 rad, are suitable bias modes (see Supplementary Note~\ref{SI-sec:biases}).
Since this analysis is based on the assumption that no aberrations are present, we expanded the PD set by including each mode with a negative amplitude (-1 rad) as well as a bias free image. 
The resulting PD set of five images should provide more robustness for the general case of a sufficiently small unknown aberration. 
For each of the five bias conditions, we collected 2, 5 and 10 single-molecule images, giving a total of 10, 25 and 50 images per algorithm run, respectively.
The plots of Fig.~\ref{fig:simulations}\textbf{b} indicate that PD provides very good corrections for aberrations of 1.0 RMS, leaving remaining aberrations close to the floor. For 1.5 RMS, PD needs at least 5 images per bias in order to achieve diffraction limited corrections at all scenarios.
The remaining phase aberration is defined as $\mathrm{err} = \sqrt{\sum_i (a_i - \hat{a}_i)^2}$,
where $a_i$ is the ground-truth amplitude of Zernike mode $Z_i$ and $\hat{a}_i$ the matching estimate. The sum is taken over the whole set of aberration coefficients (Noll 5 to 45). 
The remaining aberrations decrease for a higher total number of collected images.

For benchmarking REALM~\cite{Siemons2021REALM} we simulated the acquisition of 5, 10 and 13 single-molecule images per bias amplitude across nine amplitude steps spanning $\pm2$\,rad for each of the 17 modes (Supplementary Note~\ref{SI-sec:3N simulations}). Each bar of the REALM dataset in Fig.~\ref{fig:simulations}\textbf{b} represents the mean residual error after using the number of images specified on the horizontal axis, averaged over 30 independent runs, each consisting of 6 iterations, where the best of those iterations was chosen. 
In all scenarios, we found that the remaining wavefront error stagnated after 6 correction runs.

REALM provides diffraction limited performance at an initial aberration magnitude of 1.0 RMS at 10 and 13 images per bias amplitude. At 5 images per amplitude, diffraction limited performance is barely reached for an initial aberration magnitude of 1.0 RMS, while for a starting magnitude of 1.5 RMS the diffraction limit is not reached.
Of note, regardless of the assumed initial aberration or SBR assumptions, a remaining aberration plateau remained even after six iterations, which partly reflects the variation of axial molecule positions, which do not enter the sharpness metric. 

These results demonstrate that for wavefront sensing in single molecule imaging PD has the potential to achieve fundamentally superior efficiency compared to scalar metric driven approaches. Across all aberration magnitudes and SBR levels considered, PD consistently reaches the diffraction limit within 50 single molecule images on a level that REALM does not attain even after six iterations. To reach diffraction-limited performance, REALM requires about 9000 images, two orders of magnitude more than the roughly 50 images of PD.
This photon efficiency makes it particularly suited for live-cell SMLM where minimizing photon dose and acquisition time is critical.

\subsubsection{Experiments}

We tested our PD method experimentally for SMLM (dSTORM~\cite{heilemann2008subdiffraction}) of nuclear pore complexes (NPC) in fixed U2OS cells expressing Nup96-Snap-tag, labeled with Alexa Fluor 647 (AF647). Due to their highly organized nanoscale structure, NPCs can serve as nanorulers to evaluate SMLM performance~\cite{thevathasan2019nuclear}. 

\begin{figure}[H]
 \centering
        \includegraphics[width=1\textwidth]{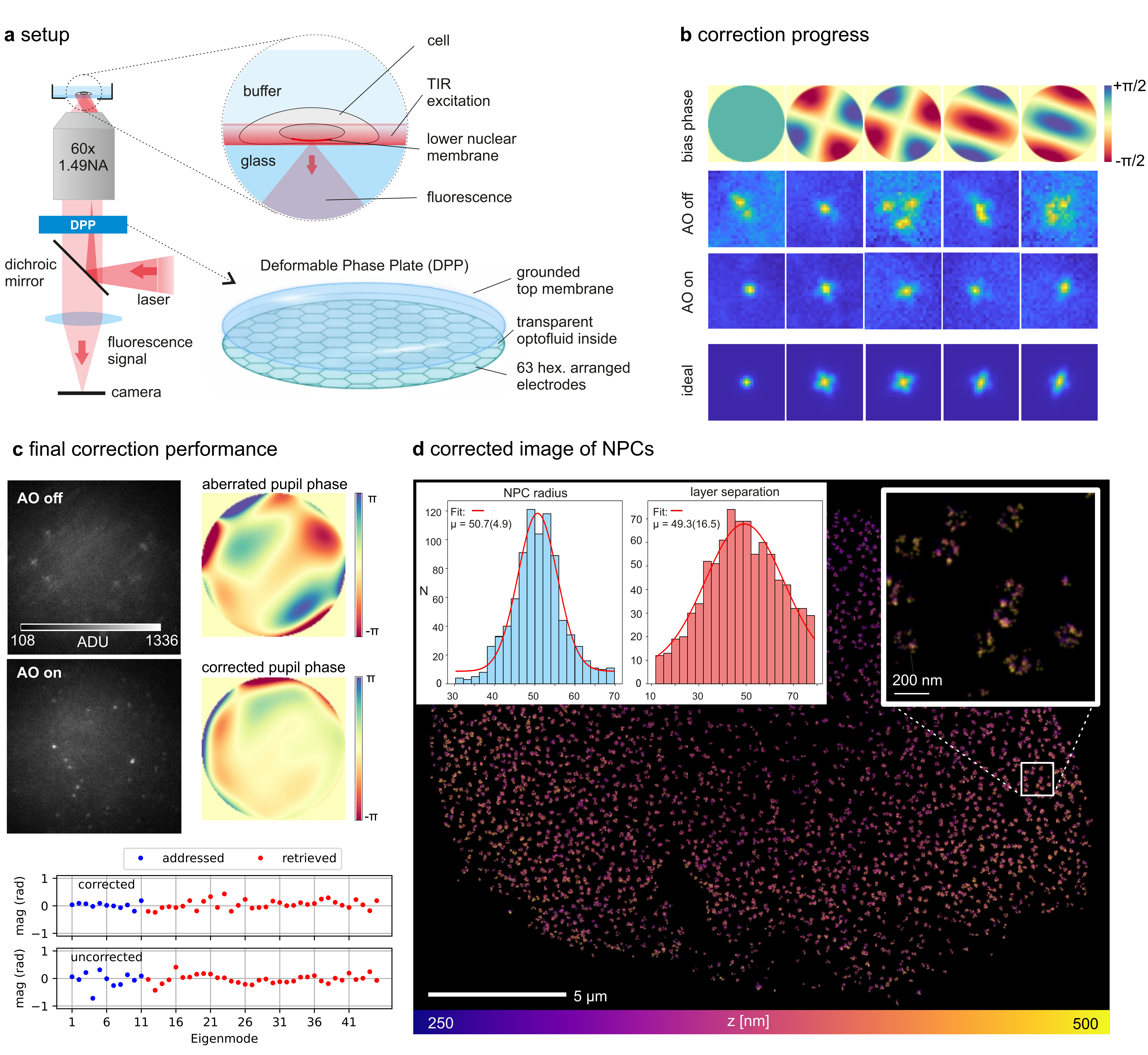}
\caption{\textbf{Experimental wavefront correction through phase diversity.}
\textbf{a} Experimental setup. Cells were imaged in an inverted TIRF microscope,
with the transparent phase modulator (DPP) mounted underneath the objective lens.
\textbf{b} Correction procedure. The first row shows the five PD test phases; the
rows below show single-molecule images taken before correction and after the
fifth and final correction iteration. The last row shows simulated ideal molecule
images for comparison (i.e., without aberrations and without noise).
\textbf{c} Raw camera images before and after correction, with the corresponding
pupil phases and eigenmode decompositions. Only the low-order modes marked by blue
dots are included in the physical correction.
\textbf{d} SMLM image of nuclear pore complexes (NPCs) acquired after physical
aberration correction with the DPP. The histograms show that the data quality is
sufficient to correctly determine the radius of the NPC rings and their axial
separation (units in nm).}
\label{fig:PD experimental}
\end{figure}

To execute our PD scheme and correct aberrations physically, we equipped our inverted TIRF microscope with a deformable phase plate (DPP)~\cite{2021JOptM1c4502R}, a recently developed optofluidic light modulator featuring 63 actuators, which is transmissive and can be placed directly underneath the objective lens (see Fig.~\ref{fig:PD experimental}\textbf{a}). 
Prior to integrating the DPP into our SMLM setup, we performed an interferometric calibration and derived a set of eigenmodes, which the DPP can shape with higher fidelity than Zernike modes (Supplementary Note~\ref{SI-sec:Calibration of the DPP}). 
For PD, a new set of five suitable bias phase patterns was chosen among these eigenmodes. They are shown in the top row of Fig.~\ref{fig:PD experimental}\textbf{b}. 

Prior to the measurements, an initial AO routine on fluorescent microbeads was conducted to characterize and compensate system aberrations. 
We then placed a sample dish containing fixed U2OS cells onto the microscope stage and brought the lower nuclear membrane into focus.
We then artificially introduced random aberrations of 1.7\,rad RMS via the DPP, composed of Zernike modes $Z_5$ to $Z_{11}$. This magnitude exceeds the $\sim$1\,rad limit of previous metric-based AO-SMLM approaches~\cite{Siemons2021REALM} and is comparable to sample-induced aberrations measured at a similar wavelength in mouse brain slices at 50\,\textmu m depth (1.4\,rad RMS)~\cite{park2023label}.
These strong aberrations corrupted any attempts to localize individual fluorophores attached to the NPCs, rendering the construction of SMLM images impossible. A raw camera image of molecules taking under these conditions is shown in Fig.~\ref{fig:PD experimental}\textbf{c}. It was, however, still possible to execute our PD scheme, and the majority of aberrations could be successfully measured and compensated in five consecutive PD iterations. For each of the five applied bias phases we recorded 50 camera images, each with an exposure time of \(20\,\mathrm{ms}\). From each set of 50 images we selected and cropped the ten best single molecule images as input for the phase retrieval algorithm. A single PD iteration therefore operated on only 50 single molecule images. 

Aberration retrieval was performed using the mentioned Levenberg--Marquardt algorithm in the Zernike basis up to Noll index 63. After retrieval, Zernike modes with Noll indices 1--4 were excluded to prevent that our correction shifts the image. Finally, the resulting pupil phase was converted to the DPP eigenbasis and its negative was applied to the DPP for physical aberration compensation. 

Figure~\ref{fig:PD experimental}\textbf{c} summarizes the results of the PD correction. It shows raw camera frames taken before and after correction as well as the corresponding pupil phases and their DPP eigenmode decomposition. Of note, only lower order modes (marked by blue dots in the plot) have been considered for the physical correction, as we found that including higher modes introduced additional aberrations due to a limited control accuracy of the DPP. 
Finally, Figure~\ref{fig:PD experimental}\textbf{d} presents an SMLM image of the lower nuclear membrane taken after aberration correction, clearly revealing hundreds of NPCs. Statistical evaluation of the data (see Materials and Methods) allowed to determine the NPC ring radius and axial separation correctly, which proves that the PSF was well corrected. 

\subsection{Parallelized modal wavefront sensing in three-photon microscopy}

In three-photon excitation fluorescence microscopy, image formation is governed by the nonlinearity, which provides optical sectioning and also determines how aberration information is encoded. Because three-photon absorption cross sections are extremely small, image acquisition times are comparatively long, reaching the order of seconds~\cite{wang2020three, ouzounov2017vivo}. Together with our finding that, for a three-photon process, aberration information is mostly contained in the signal variations caused by the applied bias phases, this suggests that recording a full image for each bias phase is unnecessary. In order to maximize the information per measurement time, we propose to refrain from taking full images. Instead we maximize the signal photon flux by performing a single measurement with increased excitation power, with the excitation laser distributed over multiple foci using diffractive beam splitting, so that the peak intensity in each focus remains moderate. 

To test whether this conclusion holds for realistic samples with extended structures and background, we compared two measurement strategies for a simulated neuron at a peak SBR of 10 (Fig.~\ref{fig:FI_parked}\textbf{a}; details in Supplementary Note~\ref{SI-sec:FI_count_shape}). In the first, a full image is scanned for each bias phase, so that both shape and count information can be exploited. In the second, the focus is parked at a single position inside the labeled cytoplasm of the soma, and only the photon count is recorded. In both cases, the object brightness and the background are treated as unknown. For linear excitation, the parked focus provides about 60 times less aberration information per detected signal photon than the scanned image, since aberrations barely change the total signal (Fig.~\ref{fig:FI_parked}\textbf{b}). For two-photon excitation, this ratio drops to about 1.7, and for three-photon excitation to about 1.1. In 3P microscopy, recording the integrated signal of a parked focus thus yields practically the same aberration information per detected signal photon as acquiring a full image. At the same time, it is considerably more efficient in practice: the parked focus continuously excites labeled material, whereas a scanned image spends much of its acquisition time on weakly labeled or unlabeled regions. 

The count share of the information depends on the sample, however. Figure~\ref{fig:FI_parked}\textbf{c} shows it for 3P excitation as a function of object size and SBR. For point-like objects at low SBR, the image shape still carries most of the information, and photon counts dominate only at SBR~$\gtrsim 100$. For objects larger than about two excitation wavelengths, in contrast, counts dominate already at an SBR of about 2. An image-free sensing scheme is therefore most effective when the foci are placed in extended labeled structures, such as cell bodies.

\begin{figure}[H]
    \centering
    \includegraphics[width=\textwidth]{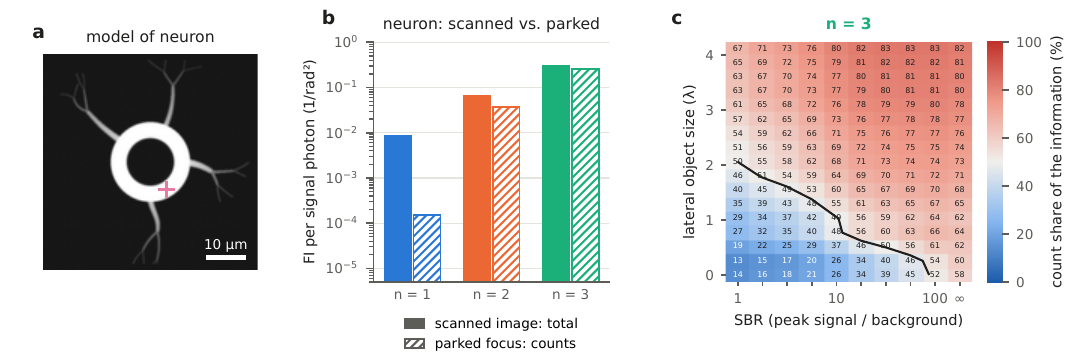}
    \caption{\textbf{Aberration information from a parked focus versus a scanned image.} \textbf{a} Simulated 3P image of a neuron model (soma of 20\,\textmu m diameter with an unlabeled nucleus and branching dendrites) at SBR~=~10 and 1300\,nm excitation. The pink cross marks the position of the parked focus. \textbf{b} Fisher information per detected signal photon for a scanned image (total information, solid bars) and for a parked focus, where only the photon count is recorded (hatched bars), for one-, two- and three-photon excitation ($n = 1, 2, 3$). \textbf{c} Count share of the aberration information for 3P excitation as a function of the SBR (peak signal over background) and of the lateral size of a uniformly labeled cuboid object, given in units of the excitation wavelength $\lambda$. The black line marks a count share of 50\,\%. All calculations assume 16 images in which the Zernike modes Noll 4--11 are biased by $\pm 0.5$\,rad around a random aberration offset of 0.5\,rad RMS; object brightness and background are treated as unknown. Details are given in Supplementary Note~\ref{SI-sec:FI_count_shape}.}
    \label{fig:FI_parked}
\end{figure}

To enable image-free sensing while minimizing the risk of sample damage and photobleaching, we propose to add a diffractive, beam-splitting hologram to the bias phases, which distributes the excitation power over multiple (here seven), closely spaced foci (see Fig.~\ref{fig:intro}\textbf{c}). 
For the same peak intensity in each focus, the 3P signal generated by $N$ parallel foci is $N$ times larger than that of a single focus. Hence, the same number of photons (and thus the same information) is collected in $1/N$ of the time.

\subsubsection{Experiments}

\begin{figure}
    \centering
    \includegraphics[width=\textwidth]{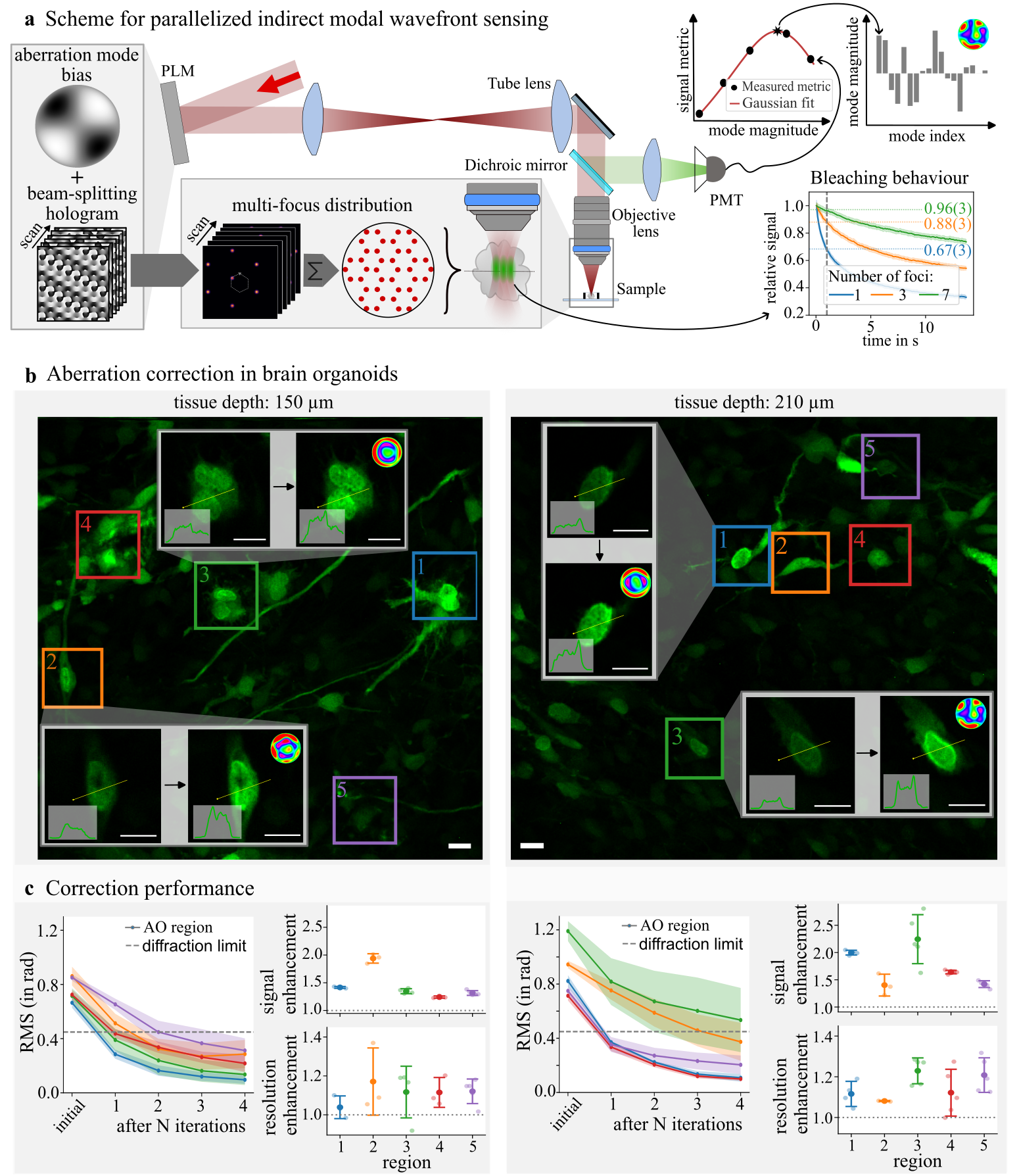}
    \caption{\textbf{Aberration correction through parallelized modal wavefront sensing.}
\textbf{a} Parallelized indirect wavefront sensing scheme. Aberration-mode biases and
beam-splitting holograms are combined and applied to a MEMS phase light modulator (PLM),
generating a multi-focus distribution. The sensing metric is the total signal collected
from all foci simultaneously by a photomultiplier tube (PMT), which maximizes photon flux
while limiting photobleaching. The graph on the lower right shows the bleaching for
similar photon flux generated by 1, 3 and 7 foci in a fluorescent calibration slide.
Mean\,$\pm$\,SD over 24 measurements; dotted lines indicate the relative signal level
after 1\,s.
\textbf{b} Aberration correction over four sensing iterations in five regions at tissue
depths of 150\,\textmu m and 210\,\textmu m in a human brain organoid. Overview: maximum
intensity projection over $\pm$20\,\textmu m around the respective depth, within which
the AO regions were selected. Insets: uncorrected and corrected image pairs with line
profiles and the measured correction wavefront. Scale bars: 10\,\textmu m.
\textbf{c} Correction performance across all regions: peak signal enhancement, FRC-based
resolution enhancement and residual aberration RMS. Mean\,$\pm$\,SD over three to five
repetitions.}
    \label{fig:MP results}
\end{figure}

Motivated by our finding that the aberration information in three-photon imaging is predominantly carried by the cumulative signal, we adapt conventional image-based modal wavefront sensing~\cite{debarre2009image, booth2007wavefront, facomprez2012accuracy} to an image-free scheme. To implement this scheme, we equip our 3P microscope with a high-resolution MEMS phase light modulator (PLM) from Texas Instruments (FFE Alpha NIR)~\cite{bartlett2021recent}, operating at a frame rate of 1.44\,kHz.  We correct 18 aberration modes, which are shift-free, orthogonalized weighted-Bessel functions~\cite{hu2026depth} adapted to our microscope (Supplementary Note~\ref{SI-sec:MP modeset}). During the measurement phase, we apply each of these modes with five bias magnitudes and measure the respective cumulative fluorescence signals generated simultaneously in seven closely spaced foci. We repeat the measurement for six different focus configurations and average the results (see Fig.~\ref{fig:MP results}\textbf{a} and Materials and Methods). The estimated correction amplitude for each mode is the peak position of a Gaussian fitted to the respective data. The choice of the different focus distributions is motivated by minimizing bleaching and tissue damage at maximal photon flux. As shown in Fig.~\ref{fig:MP results}\textbf{a}, distributing the excitation across seven foci with lateral scanning substantially reduces bleaching compared to a single focus at equivalent cumulative signal levels, increasing the relative signal after 1 s from 0.67 to 0.96.

Larger aberrations often violate the orthogonality between aberration modes, leading to undesired modal cross-coupling. To account for this effect, we incrementally improve the correction by repeating the procedure over four iterations, with a single iteration completing in 375\,ms. The entire measurement therefore finishes in 1.5~s. 

We demonstrate aberration correction in ten regions of a fixed, GFP-progerin-expressing human brain organoid at two tissue depths (see Fig~\ref{fig:MP results}\textbf{b}). For each region, images were recorded with and without correction. The peak signal enhancement was quantified as the ratio of the mean intensity of the brightest 5\,\% of pixels in the corrected image to the mean intensity at the same pixel locations in the uncorrected reference. The resolution enhancement was quantified as the ratio of the spatial frequency at which the Fourier Ring Correlation (FRC)~\cite{vanheel2005fourier} crosses the half bit threshold for the corrected image to that for the uncorrected image, with values above one indicating improved resolution. Residual aberration magnitudes were estimated from an additional sensing iteration performed after correction without applying further corrections. The results are presented in Figure~\ref{fig:MP results}\textbf{c}.

\section{Discussion}\label{sec:discussion}

Our analysis shows that the image-formation physics plays an important role in how information is encoded in indirect wavefront sensing measurements.
It can therefore guide the selection of tailored wavefront-sensing strategies, and it provides a quantitative criterion for designing them. We demonstrated this on two examples: In single molecule imaging, a few well-chosen bias images suffice to estimate many modes jointly, whereas in three-photon microscopy most of the information resides in the aberration-induced variations of the total signal, so that image acquisition can be dispensed with entirely to accelerate the aberration measurement.

Our Fisher-information analysis is local in the aberration space: the FIMs were evaluated at zero or small aberrations of 0.5~rad RMS, and the Cramér--Rao bound applies to unbiased estimators in the vicinity of the true parameters. Strictly, our conclusions therefore hold in the regime of small aberrations, roughly below 1\,rad RMS. For larger aberrations, the likelihood landscape of model-based phase diversity, as well as the metric landscape of modal indirect wavefront sensing, becomes increasingly non-convex, and both approaches can converge to local extrema. In practice, this is mitigated by iterating the measurement and correction steps.
Nevertheless, the wavefront sensing process can fail entirely if aberrations are too severe. 

In our SMLM simulations and experiments, initial aberrations of up to 1.5 and 1.7\,rad RMS were corrected within a single PD iteration and five iterations, respectively. Nevertheless, convergence from strongly aberrated starting points cannot be guaranteed in general. Moreover, model-based phase diversity depends on an accurate forward model, including the PSF model and the fidelity with which the wavefront modulator produces the bias phases, whereas metric-based methods are largely model-free. Model errors therefore translate into systematic errors of the estimated wavefront.

Our experimental test differs from imaging in real tissue in two further respects. First, the artificially introduced aberrations consisted of low-order Zernike modes only, whereas sample-induced aberrations at depths of 50--100\,\textmu m can contain substantial higher-order components~\cite{park2023label}. Since our retrieval is performed in a basis of up to 63 Zernike modes, it is in principle capable of estimating such aberrations, but their correction is ultimately limited by the number of degrees of freedom of the wavefront modulator. Second, sample-induced aberrations vary spatially, and the isoplanatic patch, i.e.\ the region over which the aberration can be considered constant, typically shrinks with depth. Joint phase retrieval then requires selecting molecules from within a single isoplanatic patch and a pupil-plane correction remains valid only within that patch.

Finally, aberration correction alone will not be sufficient to enable deep-tissue SMLM. Sufficient optical sectioning is also required, for example through light-sheet illumination~\cite{cheng2024light, cabillic2025depth}, since the faint signal of single fluorophores would otherwise be drowned by background.

For nonlinear microscopy, interference-based scatter-compensation methods~\cite{vellekoop2007focusing, blochet2017focusing, papadopoulos2017scattering, papadopoulos2020dynamic, berlage2021deep, may2021fast, qin2022deep} offer a route to measure strong aberrations and scattering, as they do not rely on the local curvature of a metric and are therefore not trapped in local optima. Combining such methods with the beam-splitting holograms introduced here appears straightforward, as both are implemented on the same phase-only modulator. However, correcting strong aberrations with a diffractive element introduces wavelength-dependent phase errors and pulse-front distortions, which broaden ultrashort pulses in time and reduce the efficiency of the nonlinear excitation~\cite{sun2015pulse}. This effect is expected to be particularly relevant for three-photon excitation, where laser pulses can be shorter than 50~fs.
Furthermore, compensating stronger aberrations is usually also accompanied with a drastic shrinkage of the isoplanatic patch, which is currently a largely unresolved problem.  
In this context it is also worth mentioning that a prerequisite of our approach is that all simultaneously generated foci lie within the same isoplanatic patch. The focus spacing therefore presents a trade-off between avoiding crosstalk between neighboring foci and keeping the foci within a region of uniform aberrations.

Our multi-focus approach parallelizes the measurement in the sample domain: several foci share the same pupil phase and their signals are summed, which increases the signal per measurement without raising the peak intensity in each focus. This is conceptually different from approaches that parallelize the measurement in the pupil domain, for instance by modulating many pupil segments simultaneously at distinct frequencies~\cite{wang2014multiplexed, tang2012superpenetration}. Both strategies are complementary and could, in principle, be combined. 

Lastly, our findings are not restricted to iterative or model-based estimators, but equally apply to machine-learning-based aberration sensing~\cite{zelger2018three, ZhangDeepL2023, hu2023universal, cheng2026physics}. A neural network can only extract information that is contained in its input data. The Fisher information of the measurement therefore bounds the achievable precision of any unbiased estimator, irrespective of whether it is implemented as an explicit model fit or a trained network. Prior knowledge learned from training data can reduce the variance below this bound, but only at the cost of a bias towards the training distribution. Consequently, the design of the measurement---which bias phases to apply, how many images to record, and whether to record images at all---matters for learned estimators as much as for conventional ones. Our framework can guide this design, for example by selecting bias phases that maximize the information on the modes of interest before a network is trained on the resulting data~\cite{zhang2025information}.

\section{Summary and Conclusion}\label{sec:conclusion}

We have analyzed indirect wavefront sensing in fluorescence microscopy from the perspective of Fisher information. Separating the Fisher information matrix into a shape and a photon-count contribution reveals that the optimal wavefront-sensing strategy is dictated by the image-formation physics. In linear widefield imaging, aberrations merely redistribute the detected photons, and the information resides almost entirely in the image shape. A few aberration-biased images therefore suffice to estimate many aberration modes jointly. In three-photon microscopy, by contrast, much information is carried by the total signal, and each measurement is sensitive mainly to the applied bias mode.

Following these principles, we demonstrated two indirect wavefront-sensing schemes. For SMLM, model-based phase diversity using five bias phases and a joint estimation of aberrations and molecule positions in simulations  performed aberration compensation with far fewer images than a state-of-the-art metric-based approach, and it enabled physical correction of strong aberrations with a transmissive deformable phase plate, restoring 3D SMLM of nuclear pore complexes. For three-photon microscopy, an image-free scheme that records the integrated fluorescence from multiple holographically generated foci corrected 18 aberration modes in human brain organoids, increasing signal and resolution in about 1.5 s.

More generally, our results show that the question of where the aberration information resides in a measurement---in the shape of an image or in its photon count---provides a practical guide for designing photon-efficient wavefront sensing across fluorescence microscopy, including for emerging learning-based approaches.


\section{Materials and Methods}

\subsection{SMLM}
\label{sec:SMLM methods}

\subsubsection*{Microscope}
SMLM experiments were conducted on an Olympus IX83 microscope with a front-illuminated Orca fusion digital CMOS camera mounted to a sideport. The objective is an Olympus APON 60XOTIRF lens with a numerical aperture of 1.49. The excitation laser is a single mode fiber-coupled Toptica iBeam smart emitting at 640~nm.
A custom-made focus-lock system was included to stabilize the focal plane axially. This system used the NIR beam of a Toptica iBeam smart laser emitting at 785~nm. A TIR reflection of the NIR laser from the coverglass/buffer interface was relayed to a fast camera (Basler ace acA640-750um) and a z-piezo (P-528.ZCD Physik Instrumente) was controlled via home-made Python code to keep the laser reflection constant on the camera. 

The wavefront modulator is a Delta 7 device from the company Phaseform, which comprises 63 transparent electrostatic actuators distributed over a circular aperture of 10~mm in a hexagonal pattern. 
Because our objective lens has an exit pupil diameter of 8.94~mm, we needed to derive a matching control matrix for the DPP, for which we performed an interferometric calibration (see Supplementary Note~\ref{SI-sec:Calibration of the DPP}). 
The DPP was mounted directly on the microscope’s nosepiece, with the objective lens attached on top of it. To accommodate the additional length, the sample stage had to be raised by a few centimeters. The DPP was not exactly conjugate to the objective’s back focal plane, but at a few centimeters distance. This violation of the Fourier relation between focal plane and DPP plane is expected to cause field-dependent correction towards the edges of extended fields of view. For the small fields of view used here ($\approx20$~\textmu m), we did not observe any adverse effects.

\subsubsection*{Levenberg-Marquardt phase-retrieval and localization algorithm}

We estimate the aberrations with a model-based maximum likelihood estimator. Assuming Poisson-distributed photon counts, we minimize the negative log-likelihood of all recorded single-molecule images jointly with respect to the parameters of the individual molecules and the global aberrations

\begin{equation}\label{eq:mle}
    \underset{\{\boldsymbol{v}_{un}\},\, \boldsymbol{a}}{\mathrm{arg\,min}}\,
    \sum_{u=1}^{U}\sum_{n=1}^{N_u}\sum_{i}
    \Big[I^{u}_{ni}(\boldsymbol{v}_{un}, \boldsymbol{a} + \boldsymbol{a}_u) - M^{u}_{ni} \log I^{u}_{ni}(\boldsymbol{v}_{un}, \boldsymbol{a} + \boldsymbol{a}_u) \Big].
\end{equation}
Here, $I^{u}_{ni}$ denotes the expected number of photons in pixel $i$ of the $n$-th single-molecule image recorded with the $u$-th phase-diversity bias, and $M^u_{ni}$ the corresponding measured count. The model depends on the parameters of the individual molecule, $\boldsymbol{v}_{un} = (x_{un}, y_{un}, z_{un}, s_{un}, b_{un})$, comprising its three-dimensional position, signal and background, and on the global aberrations $\boldsymbol{a}$ expressed as Zernike coefficients. We apply $U$ known aberration biases $\boldsymbol{a}_u$ and record $N_u$ single-molecule images per bias, in total $N = \sum_u N_u$ images.

We estimate all parameters in Eq.~\ref{eq:mle} using the Levenberg--Marquardt algorithm (LMA). Each iteration requires the solution of the damped linear system
\begin{equation}\label{eq:lm}
    \big(H + \lambda\, \mathrm{diag}(H) \big)\, \Delta \boldsymbol{p} = - \boldsymbol{g}
\end{equation}
with $\boldsymbol{p} = (\boldsymbol{v}_{11}, \dots, \boldsymbol{v}_{UN_U}, \boldsymbol{a})$ denoting all parameters, $\boldsymbol{g}$ the gradient of the negative log-likelihood, and $H = J^T W J$ its Gauss--Newton approximation of the Hessian. The matrix $J$ is the Jacobian of the model with respect to $\boldsymbol{p}$, and $W = \mathrm{diag}(1 / I^u_{ni})$ contains the Poisson weights. As the parameters $\boldsymbol{v}_{un}$ of the individual molecule images are independent of each other, the linear system to be solved has a sparse structure
\begin{equation}\label{eq:ggn}
    H = \begin{bmatrix}
        A_{11} &        & 0          &   \\
               & \ddots &            & B \\
        0      &        & A_{UN_U}   &   \\
               & B^T    &            & C
    \end{bmatrix} =
    \begin{bmatrix}
       A & B \\
       B^T & C
    \end{bmatrix}
\end{equation}
where each $A_{un}$ is the $5 \times 5$ block of the molecule parameters $\boldsymbol{v}_{un}$, $C$ the block of the aberration coefficients, and $B$ their coupling. We eliminate the molecule parameters using the Schur complement $C - B^T A^{-1} B$, where $A^{-1}$ is computed block-wise from the individual $5\times 5$ blocks $A_{un}$. Only the non-zero blocks of $H$ are computed and stored, so memory and computational cost grow linearly with the number of molecules. The LMA is able to deal with the different scaling and curvature between parameters effectively by the Gauss-Newton matrix. Only the damping parameter $\lambda$ has to be adapted, which can be done without recomputing the matrix elements. By exploiting the sparsity of the problem, the phase retrieval scales to large numbers of molecules while retaining the stability and accuracy of the LMA. 

\subsubsection*{Numerical simulations}

Single-molecule images were simulated using a vectorial model of dipole emission near a planar dielectric interface~\cite{Axelrod2012}. Each molecule image was calculated as the incoherent sum of the intensity images of three mutually orthogonal dipoles of equal strength. This corresponds to a freely rotating emitter whose rotational diffusion is fast compared to its fluorescence lifetime.

We assume an off-focus imaging setting~\cite{zelger2020defocused} with NA = 1.5, an effective pixel size of 100\,nm and an emission wavelength of 670~nm. All simulation parameters are listed in Supplementary Table~\ref{SI-tab:sim-SMLM}. In each simulated raw widefield image of the helical structure, localizations are generated by independent stochastic emission from each of the eight molecules, such that any subset of molecules may contribute to a given frame, mimicking the random on/off states of blinking fluorophores. Three signal levels of individual fluorescent molecules were simulated by drawing the per-molecule photon count from a Gamma distribution $N_\mathrm{ph} \sim \mathrm{Gamma}(k=3,\, \theta = \mu/3)$
, with means $\mu \in \{1000, 2500, 5000\}$ photons 
and a fixed background of 20 photons per pixel.
This distribution reflects the realistic photon statistics of dSTORM blinking events~\cite{Dempsey2011}: while the intrinsic per-burst photon count follows an exponential distribution, the lower tail is suppressed by a minimum-photon threshold filtering during detection, shifting the effective distribution towards a Gamma-like shape. Here, signal refers to the total number of photons emitted by a single molecule and collected by the objective. The effective photon count per SMLM frame is reduced relative to this value, as only the fraction falling within the cropped molecule window contributes to the fit; additional losses arise from the assumed sCMOS detector with a quantum efficiency of 75\,\% and a readout noise of 0.7\,e$^-$/pixel.

\subsubsection*{Experimental PD procedure}
For each of the five bias conditions, including the unbiased condition, 50 camera frames were recorded with an exposure time of \(20\,\mathrm{ms}\). Each acquisition sequence therefore comprised 250 frames, corresponding to \(5\,\mathrm{s}\) of cumulative exposure time. Single-molecules were identified in these frames and cropped with a size of $21 \times 21$ pixels. The cropped single molecule images were then filtered using a cross-correlation similarity measure to select suitable candidates for the aberration estimation. Ten single-molecule images per bias condition were selected as input for the algorithm, giving a total of 50 total images per iteration.

Joint aberration retrieval was performed using a JAX-accelerated Levenberg--Marquardt algorithm in the Zernike basis up to Noll index 63. This basis was chosen because the vectorial PSF model and retrieval algorithm had been developed and benchmarked using Zernike modes, although retrieval directly in the DPP eigenbasis is also possible in principle.

After retrieval, Zernike modes with Noll indices 1--4 were excluded, and the resulting pupil phase was converted to the DPP eigenbasis. The resulting phase estimate, \(\phi_{\mathrm{retrieved}}\), was used to update the correction applied to the device:
\begin{equation}
    \phi_{\mathrm{corr}}^{(k+1)} =\phi_{\mathrm{corr}}^{(k)} - \phi_{\mathrm{retrieved}}^{(k)},
\end{equation}
where $k$ is the PD iteration index. The acquisition, retrieval, and correction steps were repeated until convergence, at which point \(\phi_{\mathrm{corr}}\) was expected to approach the negative of \(\phi_{\mathrm{induced}}\).

\subsubsection*{NPC fitting}
Individual NPCs were identified using MIRO, a recurrent graph-neural-network-based framework that transforms localization point clouds to facilitate clustering~\cite{Pineda2025MIRO}. Subsequently, individual NPCs were fitted to a double-ring model using a maximum-likelihood approach, following the LocMoFit framework introduced in \cite{Wu2023LocMoFit}. The fitted structures had a ring radius of approximately \(50\,\mathrm{nm}\) and an axial separation between the rings of approximately \(50\,\mathrm{nm}\), in agreement with the expected structural dimensions. Without aberration correction, the peak signal-to-background ratio of the aberrated images was too low to reliably detect enough single molecules to reconstruct individual NPCs.

\subsubsection*{Preparation of U2OS-Nup96-SNAP cells}

Cells were cultivated, fixed and labeled as described in~\cite{thevathasan2019nuclear}. Briefly, cells were cultivated in DMEM (Sigma-Aldrich, \#D5796) supplemented with fetal bovine serum (Sigma-Aldrich, \#F7524) and penicillin--streptomycin (Sigma-Aldrich, \#P0781) at 37\,$^\circ$C and 5\,\% CO$_2$, and passaged under standard culture conditions. Two days prior to fixation, cells were seeded onto 8-well chambers (ibidi) coated with fibronectin (Sigma-Aldrich, \#F1141). Before fixation, cells were rinsed twice with DPBS (Sigma-Aldrich, \#D8537) to remove dead cells and debris. Cells were prefixed in buffer containing 2.4\,\% paraformaldehyde (PFA; w/v in DPBS; Fisher Scientific, \#15799150) for 30\,s and permeabilized in 0.4\,\% Triton X-100 (v/v in DPBS; Sigma-Aldrich, \#T8787) for 3\,min. Fixation was completed by incubating the cells in buffer containing 2.4\,\% PFA for 30\,min. PFA was quenched in 50\,mM NH$_4$Cl for 5\,min, and samples were washed twice with DPBS for 5\,min. To reduce unspecific binding, samples were incubated with Image-iT FX Signal Enhancer (Thermo Fisher Scientific, \#I36933) for 30\,min before staining with 1\,\textmu M BG-AF647 (New England Biolabs, \#S9136S) in 0.5\,\% (w/v) BSA in PBS supplemented with 1\,\textmu M DTT (Thermo Fisher Scientific, \#R0861) for 2\,h. To remove unbound dye, cells were washed three times with DPBS for 5\,min each. All steps were performed at room temperature.

\subsection{Three photon excitation microscopy}

\subsubsection*{Microscope}
\label{sec:3p methods}

\begin{figure}[H]
    \centering
    \includegraphics[width=\textwidth]{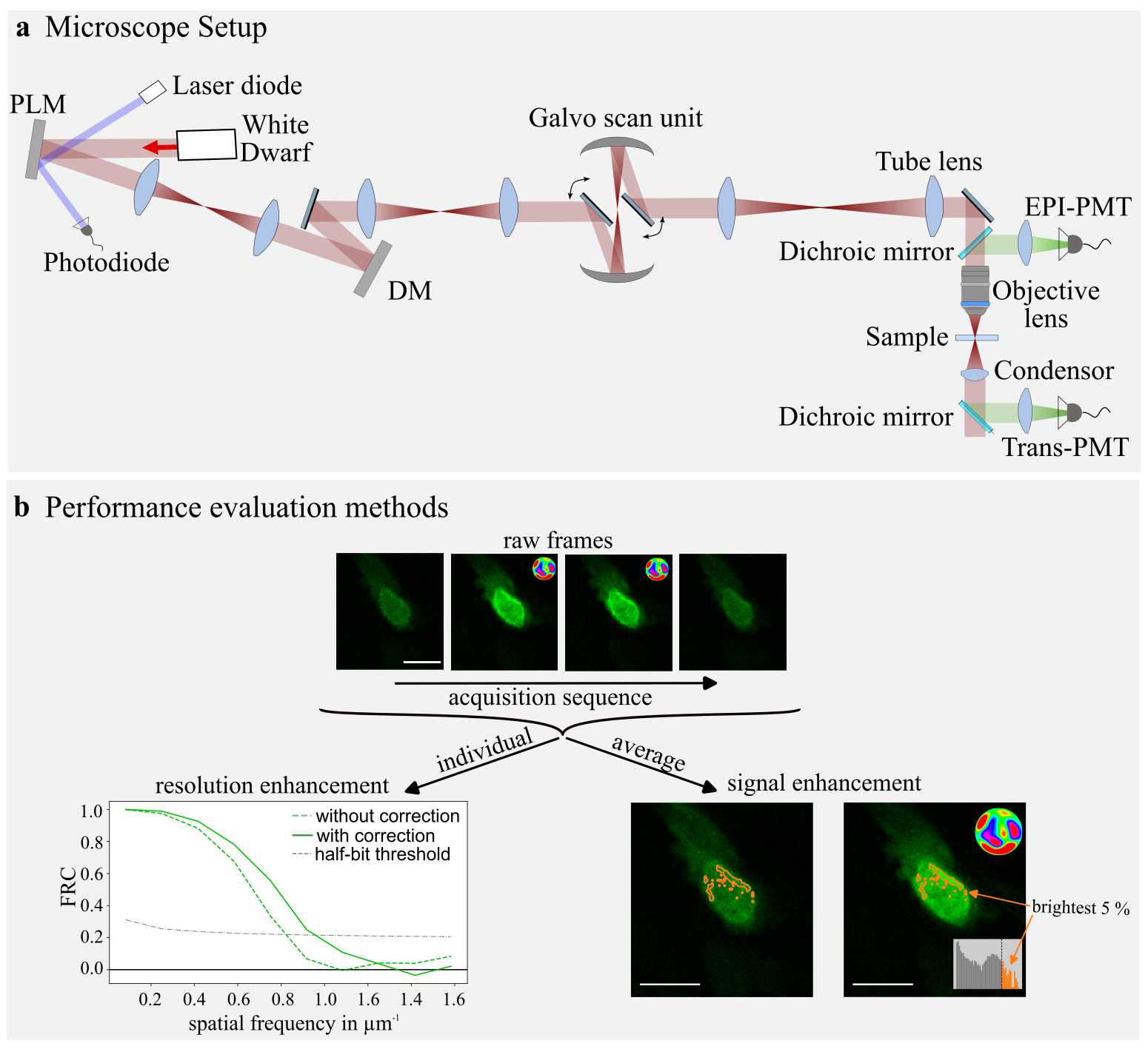}
    \caption{\textbf{Adaptive three-photon microscope and methods for evaluating AO performance.}
\textbf{a} Schematic of the multiphoton microscope. For three-photon imaging, the excitation
light from a femtosecond laser (White Dwarf, Class 5 Photonics) is scanned through the sample
by two galvanometric mirrors. Fluorescence is detected in the epi direction and the
third-harmonic generation (THG) signal in the transmitted direction, each with a
photomultiplier tube (PMT). A segmented deformable mirror (DM) is used to compensate for
system aberrations. To sense and correct sample-induced aberrations with our parallelized
wavefront sensing method, a high-resolution MEMS phase light modulator (PLM) is placed in a
plane conjugate to the back focal plane of the objective. A laser diode is used to
synchronize the PLM pattern display with the microscope acquisition.
\textbf{b} Acquisition sequence for evaluating AO performance. Four raw frames are recorded
per region in the order uncorrected, corrected, corrected, uncorrected. The two corrected and
the two uncorrected frames are each averaged. The mean of the brightest 5\% of pixels
(orange) in the averaged images defines the signal enhancement metric. Fourier ring
correlation (FRC) between the two individual frames of each condition is used to evaluate
resolution enhancement.}
    \label{fig:MP methods}
\end{figure}

Three-photon imaging was performed with a home-built galvo-scanning microscope (see Fig.~\ref{fig:MP methods}\textbf{a}) equipped with a water-immersion objective (Leica FLUOTAR 25$\times$/0.95 W VISIR, NA\,=\,0.95). The excitation beam underfills the objective back-focal plane with an underfilling ratio of 0.86 (ratio of beam waist to pupil radius). A femtosecond laser (White Dwarf, Class 5 Photonics) emitting pulses at a repetition rate of 1 MHz at a center wavelength of 1300\,nm generated three-photon excited fluorescence (3PEF) from green fluorescent protein (GFP), which was collected in epi-direction with a photomultiplier tube (Hamamatsu H10769PA-40). Additionally, third harmonic generation (THG) signal was collected in trans-direction. System aberrations were measured and corrected prior to each experiment using a segmented deformable mirror (Boston Micromachines, 492-S), with the THG signal from the coverslip serving as the sensing metric.

For parallelized wavefront sensing, a high-resolution MEMS phase light modulator (PLM; Texas Instruments FFE Alpha NIR) was placed in a plane conjugate to the objective back-focal plane. The PLM comprises $904 \times 800$ addressable mirrors with a pixel pitch of 10.8 \textmu m $\times$ 16.2~\textmu m and 5-bit phase resolution, operating at 1.44\,kHz. Phase patterns were confined to a circular pupil of 5.7\,mm diameter matched to the objective pupil.

\subsubsection*{Parallelized wavefront sensing scheme}

The sensing algorithm follows the structure of indirect modal wavefront sensing~\cite{debarre2009image, booth2007wavefront, facomprez2012accuracy}, adapted to use a parallelized cumulative signal metric rather than full images. We used a basis of 18 shift-free, orthogonalized weighted-Bessel modes~\cite{hu2026depth} adapted to the Gaussian under-filling of our microscope (Supplemantary Note~\ref{SI-sec:MP modeset}), spanning aberration orders up to the second spherical aberration.

For each mode, five bias magnitudes $b \in \{-0.8,\,-0.4,\,0,\,0.4,\,0.8\}$ were applied in turn and a corresponding signal metric was measured at each bias. To collect a large cumulative signal in a short time at reduced per-focus intensity, we holographically split the excitation beam into a hexagonal distribution of seven foci. The choice of the focus distribution is explained in Supplemental Note~\ref{SI-sec:focus distribution}. Additionally, the distribution was scanned over six lateral positions to further increase the cumulative signal while distributing the excitation dose across the sample and to make the scheme more robust for tissues with sparse fluorescence distributions. Scanning was performed by updating the hologram on the PLM rather than moving the galvanometric mirrors. One iteration thus comprised 30 pattern updates per aberration mode, requiring about 20~ms in total.
The holograms were calculated with a weighted Gerchberg--Saxton (GSW) algorithm~\cite{dileonardo2007computer}, ensuring similar intensities in the individual foci and thus equal weighting of the fluorescence generated in each focus. Each displayed phase pattern was composed of three parts: the wavefront sensing bias phase pattern, the computer-generated hologram for creating the multi-focus distribution, and the accumulated correction from previous iterations. The phase patterns were precomputed on a GPU and fluorescence acquisition was synchronized to the PLM pattern display via an FPGA. For synchronization purposes, a trigger signal was derived whenever a specific grating displayed at the PLM diffracted a red diode laser beam into a photo diode, similar to the procedure in Ref.~\cite{munoz2026fast}.  

The optimal correction amplitude for each mode was determined by fitting the five metric values with a Gaussian:
\begin{align}
    m(b) = a\cdot\exp\!\left(-\frac{(b - b_\mathrm{opt})^2}{2\sigma^2}\right) + c,
\end{align}
where $b_\mathrm{opt}$ is the optimal correction amplitude. Modes for which the 68\,\% confidence interval of $b_\mathrm{opt}$ exceeds $\pm 0.1$ were discarded and their correction was set to zero. Accepted corrections were accumulated in the background pattern for subsequent iterations and later imaging. The sensing sequence was applied for four iterations, each taking 375\,ms. An additional iteration without applying the result provided an estimate of residual aberration magnitudes.

For performance evaluation (see Fig.~\ref{fig:MP methods}b), two fluorescence images with and without correction were recorded with galvanometric scanning. To account for photobleaching, an uncorrected reference was recorded both before and after the corrected image. Signal enhancement was evaluated by comparing the averaged images with and without correction. The Fourier Ring Correlation (FRC) was computed from the two individual acquisitions of each condition.

\subsubsection*{Preparation of human brain organoids}

A human control induced pluripotent stem cell (hiPSC) line was engineered to carry a human GFP-T2A-progerin (GFP-PROG) construct under the control of a tetracycline response element, enabling temporal control of progerin expression via doxycycline hyclate (DOX) induction~\cite{barmpa2024modeling}. Dorsal brain organoids were generated from GFP-PROG hiPSCs as previously described~\cite{lancaster2017guided, esk2020human}. hiPSCs were cultured until 70\,\% confluency and dissociated with Accutase to obtain a single-cell suspension. 9000 cells were seeded in each well of an ultra-low attachment 96-well plate (Corning, \#COR3-7007) in iPS Brew medium supplemented with 0.1\,\% Y-27632 (Rock Inhibitor, Miltenyi, \#130-104-169) and 1\,\% Penicillin/Streptomycin (10,000 U/mL) (Sigma-Aldrich, \#P4333-100ML). After 72 h, half of the medium was replaced with fresh iPS Brew without supplements. On day 6, the medium was switched to Neural Induction Medium (NIM). NIM consisted of DMEM/F12 (Thermo Fisher, \#21331046), 1\,\% GlutaMAX-I (Thermo Fisher, \#35050-038), 1\,\% N2 supplement (Thermo Fisher, \#17502001), 1\,\% MEM-NEAA, and 1 µg/ml Heparin (Sigma-Aldrich, \#H3149-10KU). NIM medium was replaced daily until day 10, when aggregates were transferred to 10 cm culture dishes pre-treated with Anti-adherence solution (Stem Cell Technologies) and containing NIM supplemented with 1\,\% Matrigel (BD Biosciences, \#BDL356234). The medium was replaced on days 13 and 14 with NIM supplemented with 3 µM CHIR99021 (Axon Medchem, \#Axon 1386) to guide the differentiation to a dorsal forebrain identity. Organoids were switched to differentiation medium on day 19 and transferred to an orbital shaker set to 58 rpm inside the incubator. Differentiation medium consisted of a 1:1 mix of DMEM/F12 and Neurobasal medium (Thermo Fisher, \#21103-049), 0.5\,\% N2 supplement, 0.1 mM MEM-NEAA, 1\,\% Anti-Anti solution (Thermo Fisher, \#15240062), 1\,\% B27 +/- vitamin A supplement (Thermo Fisher, \#12587010 and \#17504-001), 0.025\,\% insulin (Sigma-Aldrich, \#I9278-5ML), 0.035\,\% 2-Mercaptoethanol, 1\,\% ascorbic acid (Sigma, \#A4403-100MG), 1\,\% sodium bicarbonate (Thermo Fisher, \#25080094). From day 30 on, progerin induction in the brain organoids was accomplished using 2 µg/mL of DOX (Sigma-Aldrich, \#D9891-1G). 
Media changes with DOX/DMSO were performed every 48 or 72 h, and organoids were collected on day 150 of the culture.

Organoids were fixed in 4\,\% PFA for two hours at RT, followed by three washes with 1x PBS, pH 7.4, for 10 minutes each. Fixed organoids were immersed in glycerol/fructose solutions until imaging: The organoids were transferred to a 60\,\%vol/vol glycerol (Thermo Fisher, \#10021083) and 2.5 M fructose (Sigma-Aldrich, \#F0127-100G) in PBS, stored at 4°C until they had sunk and moved to -21°C for long-term storage.

For three-photon imaging, we glued a ring spacer onto an objective slide, within which the organoids were placed. The ring was filled up with the glycerol/fructose solution and covered with a coverslip. 

\bmhead{Data Availability}

Data underlying this study is available on reasonable request.

\bmhead{Code Availability}

The code used for phase-diversity-based wavefront sensing is available at \url{https://github.com/simo343/mlegpu}.

\bmhead{Acknowledgments}

Funding: FWF 10.55776/P36022, FWF 10.55776/P36687, FWF 10.55776/F78

\bmhead{Author contributions}
S.M. and A.J. conceived the study. 
J.G.M. performed the SMLM simulations and experiments and characterized and calibrated the DPP. 
E.E. performed the 3P imaging experiments, implemented the wavefront sensing scheme, and contributed to the characterization and calibration of the DPP. 
S.M. conceived and implemented the LMA algorithm, performed SMLM simulations, implemented and operated the PLM for 3P imaging, and supported the 3P experiments. 
A.J. performed the 3P imaging simulations and supported the experiments. 
A.G. provided the cells and supported the SMLM measurements. 
E.G. and F.E. provided the organoid samples. 
A.G., E.G., F.E., M.R.-M. and G.S. contributed to scientific discussions. 
J.G.M., S.M., E.E. and A.J. wrote the manuscript, with contributions from A.G., E.G. and F.E. 
All authors discussed the results and reviewed the manuscript.

\section*{Declarations}

The authors declare no conflict of interest.

\bibliography{sn-bibliography}






\end{document}


\maketitle
\tableofcontents
\newpage

\section{Separating the Fisher information into shape and count contributions}
\label{SI-sec:FIM}

Fisher information quantifies how sensitively the probability distribution of measured observables depends on an unknown parameter. Through the Cramér--Rao bound, it determines the best achievable precision of any unbiased estimator of that parameter~\cite{kay1993fundamentals, ober2004localization, chao2016fisher}.
In the special case of aberration measurements from fluorescence images, the probability distribution is the point spread function $h$, the parameters of interest are modal coefficients $\alpha_j$ describing the aberration phase in the pupil, and the observables are pixel intensities $\lambda_i$, with pixel index $i$, in one or multiple images.

Let us assume that we image a single, in-focus point emitter, for example a fluorescent molecule, in the presence of background.
The expected photon count $\lambda_i$ in pixel $i$ is the sum of a signal term, which is a scaled version of the point spread function taken to the power of the nonlinearity $n$, and a background term $b_i$:
\begin{equation}
\lambda_i(\boldsymbol{\alpha}) = C~h^n_i(\boldsymbol{\alpha}) + b_i,
\label{eq:image equation}
\end{equation}
where $C$ is a real-valued scaling parameter. We assume that the background, which may originate from out-of-focus sources, does not depend on the aberrations to be estimated~\footnote{Strictly speaking the background can also be aberration-dependent, it can e.g. increase when aberrations are present and the out-of-focus sources are closely located. For simplicity we assume it to be constant in this analysis.}.
Introducing the total expected photon count of the image
\begin{equation}
    N(\boldsymbol{\alpha}) = \sum_i \lambda_i(\boldsymbol{\alpha}) = \Lambda(\boldsymbol{\alpha}) + B,
    \label{eq:total_count}
\end{equation}
where $\Lambda(\boldsymbol{\alpha}) = C\sum_i h^n_i(\boldsymbol{\alpha})$ is the total signal and $B = \sum_i b_i$ the total background, and the normalized spatial photon distribution
\begin{equation}
    q_i(\boldsymbol{\alpha}) = \frac{\lambda_i(\boldsymbol{\alpha})}{N(\boldsymbol{\alpha})}, \qquad \sum_i q_i(\boldsymbol{\alpha}) = 1,
\end{equation}
we can rewrite Eq.~\ref{eq:image equation} as
\begin{equation}
\lambda_i(\boldsymbol{\alpha}) = N(\boldsymbol{\alpha})\cdot q_i(\boldsymbol{\alpha}).
\label{eq: image formation}
\end{equation}
From this equation we see that the image can, for any nonlinearity $n$ and any background, be written as the product of a total photon count $N$ and a normalized spatial distribution $q_i$, which both depend on the aberrations.
For a Poissonian photon noise model and neglecting other noise sources, the Fisher information matrix of an image $\lambda$ is
\begin{equation}
F_{mn}
=
\sum_i
\frac{1}{\lambda_i(\boldsymbol{\alpha})}
\frac{\partial \lambda_i(\boldsymbol{\alpha})}{\partial \alpha_m}
\frac{\partial \lambda_i(\boldsymbol{\alpha})}{\partial \alpha_n}.
\label{eq:fisher_information}
\end{equation}
Inserting Eq.~\ref{eq: image formation}, with $\partial \lambda_i/\partial \alpha_m = q_i\,\partial N/\partial\alpha_m + N\,\partial q_i/\partial\alpha_m$, yields (omitting the argument $\boldsymbol{\alpha}$)
\begin{equation}
F_{mn} = \frac{1}{N}\frac{\partial N}{\partial \alpha_m}\frac{\partial N}{\partial \alpha_n}\sum_i q_i
+ \frac{\partial N}{\partial \alpha_m}\sum_i \frac{\partial q_i}{\partial \alpha_n}
+ \frac{\partial N}{\partial \alpha_n}\sum_i \frac{\partial q_i}{\partial \alpha_m}
+ N\sum_i \frac{1}{q_i}\frac{\partial q_i}{\partial \alpha_m}\frac{\partial q_i}{\partial \alpha_n}.
\end{equation}
Because $\sum_i q_i = 1$ and hence $\sum_i \partial q_i/\partial\alpha_m = 0$, the two cross terms vanish, and the Fisher information splits into a part that contains exclusively information about the image shape and a part that contains exclusively information about the total photon count:
\begin{equation}
F_{mn} = F^{\mathrm{shape}}_{mn} + F^{\mathrm{count}}_{mn},
\end{equation}
\begin{equation}
F^{\mathrm{shape}}_{mn} =
N(\boldsymbol{\alpha})\sum_i
\frac{1}{q_i(\boldsymbol{\alpha})}
\frac{\partial q_i(\boldsymbol{\alpha})}{\partial \alpha_m}
\frac{\partial q_i(\boldsymbol{\alpha})}{\partial \alpha_n},
\label{eq:F_shape}
\end{equation}
\begin{equation}
F^{\mathrm{count}}_{mn} =
\frac{1}{N(\boldsymbol{\alpha})}
\frac{\partial N(\boldsymbol{\alpha})}{\partial \alpha_m}
\frac{\partial N(\boldsymbol{\alpha})}{\partial \alpha_n}
=
\frac{1}{\Lambda(\boldsymbol{\alpha}) + B}
\frac{\partial \Lambda(\boldsymbol{\alpha})}{\partial \alpha_m}
\frac{\partial \Lambda(\boldsymbol{\alpha})}{\partial \alpha_n}.
\label{eq:F_signal}
\end{equation}
This decomposition is exact and has a simple statistical interpretation: a set of independent Poisson-distributed pixel values is equivalent to a Poisson-distributed total photon number together with a multinomial distribution of these photons over the pixels, and the information of both parts adds. $F^{\mathrm{count}}$ is the information contained in the total number of detected photons, and $F^{\mathrm{shape}}$ the information contained in their spatial distribution.

Background reduces both contributions. The count information is diluted by the factor $\Lambda/(\Lambda+B)$ compared to the background-free case, since a given aberration-induced change of the signal becomes a smaller relative change of the total photon number. The shape information is reduced because the normalized distribution $q_i = (C h^n_i + b_i)/(\Lambda + B)$ is a mixture of the signal distribution and the background distribution, such that pixels in which the background dominates, typically in the dim outer parts of the PSF, contribute little. In the background-free case, $B = 0$, $N = \Lambda$, and $q_i$ equals the normalized signal distribution $p_i = C h^n_i/\Lambda$.

If, as in Supplementary Note~\ref{SI-sec:FI_count_shape}, the brightness $C$ and the background are not known, they have to be estimated together with the aberrations. In this case, the information on $\boldsymbol{\alpha}$ is given by the Schur complement of the full Fisher information matrix with respect to these nuisance parameters, which reduces the achievable precision further.

For linear fluorescence imaging, phase aberrations only redistribute photons on the camera but have otherwise no influence on the cumulative signal. In this case, $\Lambda(\boldsymbol{\alpha}) = \mathrm{const.}$ and consequently $F^{\mathrm{count}} = 0$ according to Eq.~\ref{eq:F_signal}, irrespective of the background. Strictly, this requires that the image window is large enough to capture all signal photons; in a finite window, aberrations can scatter part of the signal outside of it, leading to a small count contribution also for linear imaging (see Supplementary Note~\ref{SI-sec:FI_count_shape}).
Of note, this changes if one uses a spatial discriminator such as a pinhole, which selects a spatial region of interest. In such cases the total signal can indeed be used to measure aberrations in wavefront sensorless schemes~\cite{booth2002adaptive}.
Conversely, for nonlinear fluorescence excitation, $\Lambda(\boldsymbol{\alpha})$ is not constant anymore and therefore $F^{\mathrm{count}} > 0$.

Using Eqs.~\ref{eq:fisher_information},~\ref{eq:F_shape} and~\ref{eq:F_signal} it is possible to calculate Fisher information matrices $F_{mn}$, $F_{mn}^{\mathrm{shape}}$ and $F_{mn}^{\mathrm{count}}$ for any number of images of the object. In case multiple images are taken, the total Fisher information matrices are the sums of the respective matrices of the individual images.

\begin{figure}[H]
    \centering
    \includegraphics[width=1\linewidth]{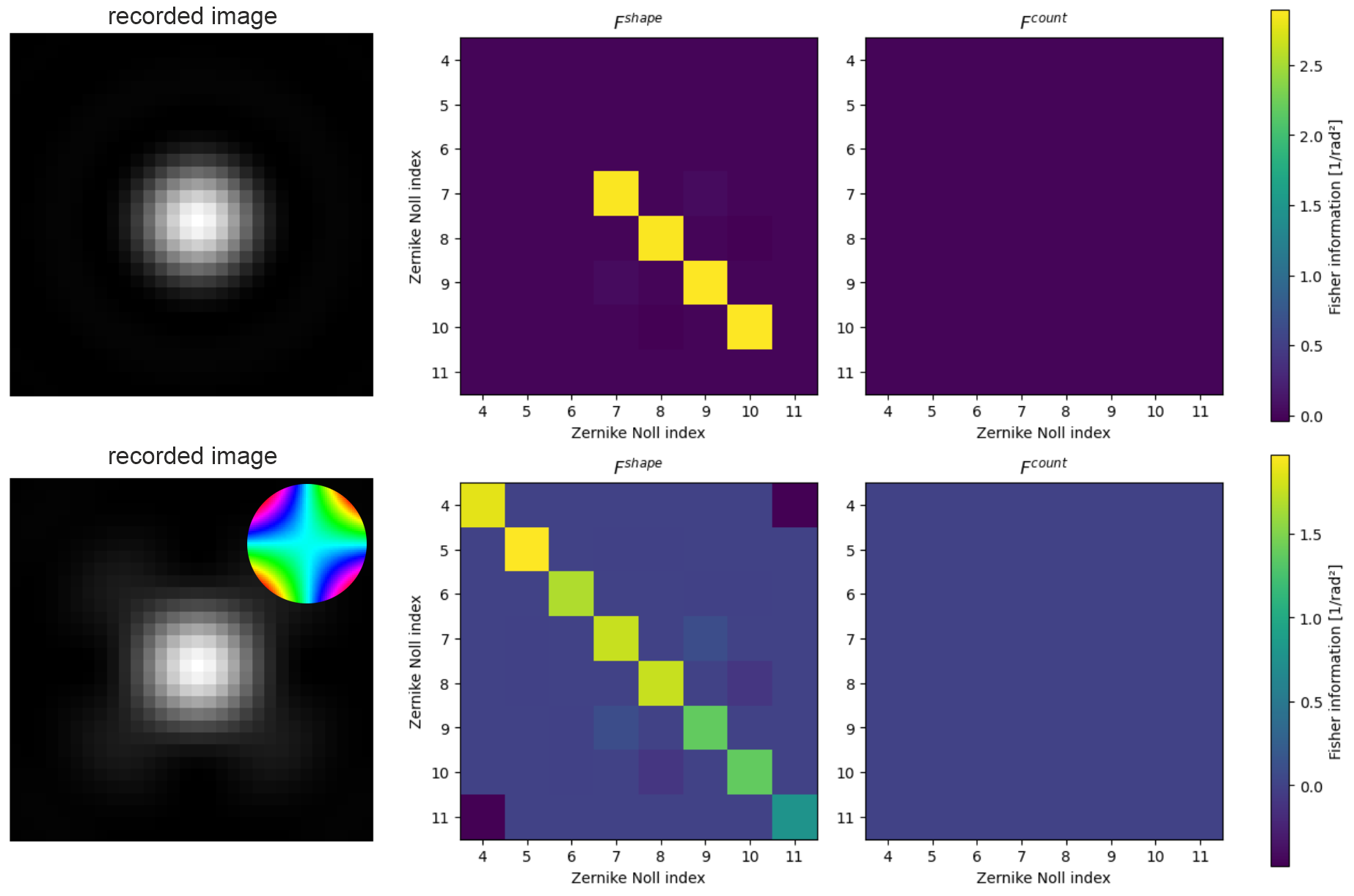}
    \caption{\textbf{Fisher information matrices of image shape and total photon count for linear fluorescence imaging.} Top row: the image of an aberration-free, in-focus point emitter (left) is informative with respect to odd-parity modes such as coma (Noll 7, 8) and trefoil (9, 10), but not with respect to even-parity modes such as defocus (4), astigmatism (5, 6) and spherical aberration (11), as shown by the shape FIM (middle). The total photon count carries no information, corresponding to a zero count FIM (right).
    Bottom row: when biased by an even-parity mode such as astigmatism (inset, 0.5\,rad RMS), the image becomes sensitive to all considered modes, which explains the suitability of such biases for phase diversity. FIM show information per photon.}
    \label{fig:FI_linear}
\end{figure}

Supplementary Fig.~\ref{fig:FI_linear} shows $F^{\mathrm{shape}}$ and $F^{\mathrm{count}}$ for a single linear fluorescence image of an in-focus point emitter. The pupil aberrations were modeled using $M = 8$ Zernike modes (ranging from Noll indices $m = 4$ to $m = 11$).
While the total counts provide no information as expected, some diagonal elements of $F^{\mathrm{shape}}$ belonging to modes of even parity symmetry are zero and the matrix is singular. Therefore, not all aberration coefficients are locally identifiable from this image alone. For an ideal centrosymmetric pupil observed exactly in focus, aberrations of positive and negative amplitude associated with an even-parity mode produce identical intensity distributions. Consequently, the image contains no first-order information about these coefficients at zero aberration.

The estimation problem can be eased by taking an ``aberration biased'' image instead, where a small amount of an even-parity mode (such as defocus or astigmatism) is applied to the light field in the pupil plane via a spatial light modulator to break the symmetry. The respective matrix $F^{\mathrm{shape}}$ has a well-balanced diagonal, indicating that all aberration parameters can be estimated with comparable precision.

This example illustrates that at least for linear fluorescence imaging, one or few aberration-biased test images can contain sufficient information to estimate a complex aberration wavefront.

The situation is different for nonlinear imaging, where aberration-biased images exhibit more subtle spatial variations and consequently contain reduced information in the shape. The aberration-induced drop in total photon counts, however, is informative, but only with respect to the chosen bias aberration. This is illustrated in Supplementary Fig.~\ref{fig:FI_cubic} for 3-photon imaging. The figure shows $F^{\mathrm{shape}}$ and $F^{\mathrm{count}}$ for a single molecule image with astigmatic aberration bias.
Because the total photon count represents only a single scalar quantity, $F^{\mathrm{count}}$ of a single image has rank one and is singular, and many images must be taken, with different biases applied, to obtain an approximately diagonal Fisher matrix.
This strategy is well-known in the AO community and commonly referred to as indirect modal wavefront sensing~\cite{debarre2009image, booth2007wavefront}.
In case the physical image model is entirely known, including how many photon counts are expected for a given aberration, measuring $M$ bias images is theoretically sufficient to estimate $M$ aberration coefficients.
As this is usually unknown, most practical implementations take at least $M+1$~\cite{booth2006wave, booth2007wavefront}, $2M+1$~\cite{debarre2009image} or $3M$~\cite{debarre2007image} bias images.

\begin{figure}[H]
    \centering
    \includegraphics[width=1\linewidth]{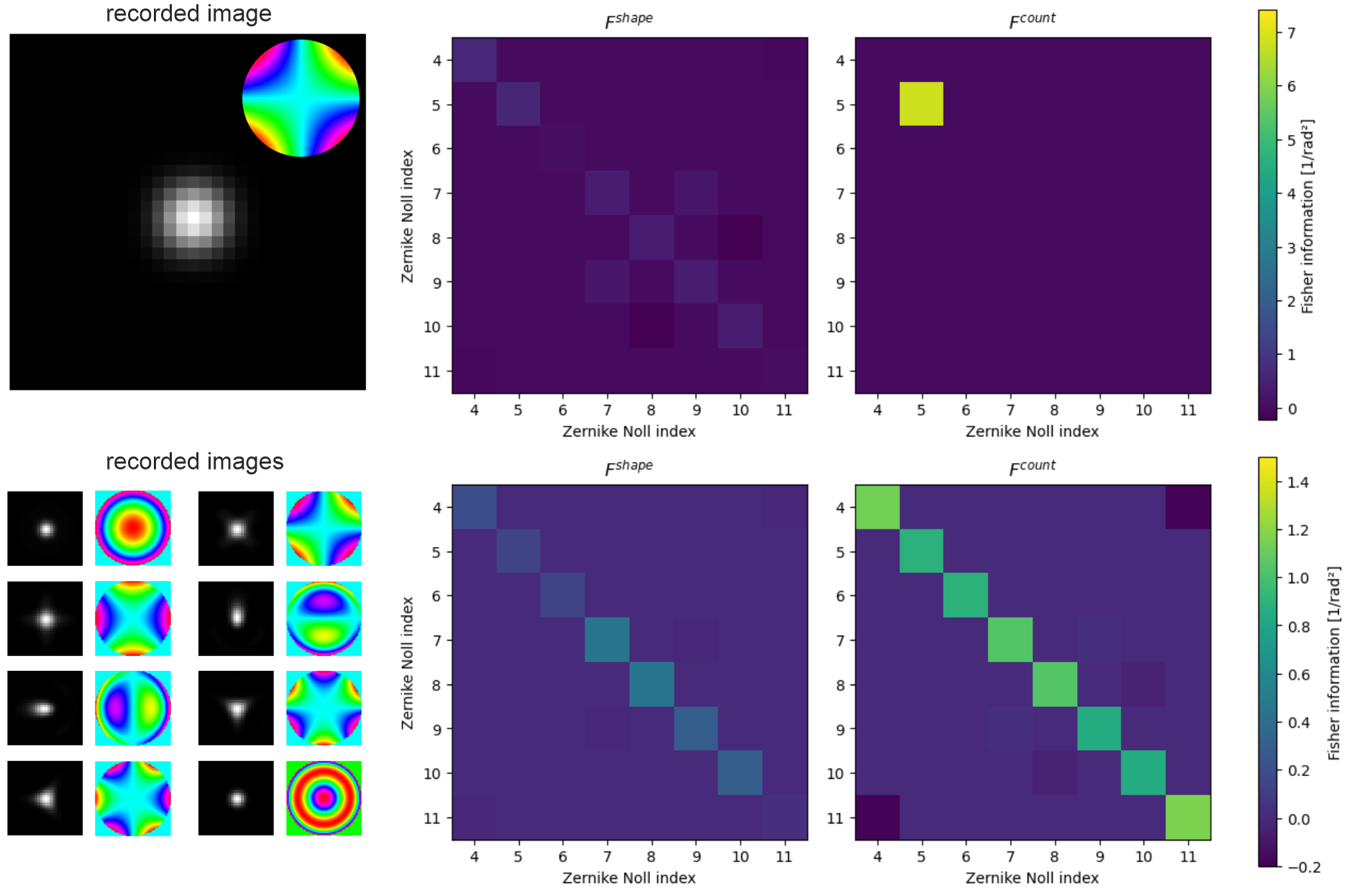}
    \caption{\textbf{Fisher information matrices of image shape and total photon count for three-photon fluorescence imaging.} Top row: due to the nonlinearity, which suppresses fine details of the PSF, even an astigmatism-biased image (inset) contains little aberration information in its shape (middle panel). The drop in total signal, however, is highly informative, but only with respect to the applied bias mode (right panel).
    Bottom row: an approximately diagonal FIM is obtained from eight images, each biased with a different mode (Noll 4--11, 0.5\,rad RMS), which explains the working principle of indirect modal wavefront sensing. FIM show information per photon.}
    \label{fig:FI_cubic}
\end{figure}

One way to quantify the relative information fractions contained in $F^{\mathrm{shape}}$ and $F^{\mathrm{count}}$ is to calculate the mean values of the ratios of the respective Fisher matrix diagonals. This is feasible when $M$ bias images are taken, because all involved Fisher matrices are approximately diagonal.
\begin{equation}
    \eta_{\mathrm{shape}} = \frac{1}{M}\sum^M_{m=1}\frac{F^{\mathrm{shape}}_{mm}}{F_{mm}}
\label{Eq:eta_shape}
\end{equation}
\begin{equation}
    \eta_{\mathrm{count}} = \frac{1}{M}\sum^M_{m=1}\frac{F^{\mathrm{count}}_{mm}}{F_{mm}}
\label{Eq:eta_count}
\end{equation}
The percentages in the pie charts of Supplementary Fig.~\ref{fig:FI_nonlinearity} have been calculated using these equations, assuming 19 aberration-biased test images (Zernike defocus to 2nd spherical in the Noll indexing scheme) with bias magnitudes of 0.5~rad RMS.

\begin{figure}[H]
    \centering
    \includegraphics[width=0.6\linewidth]{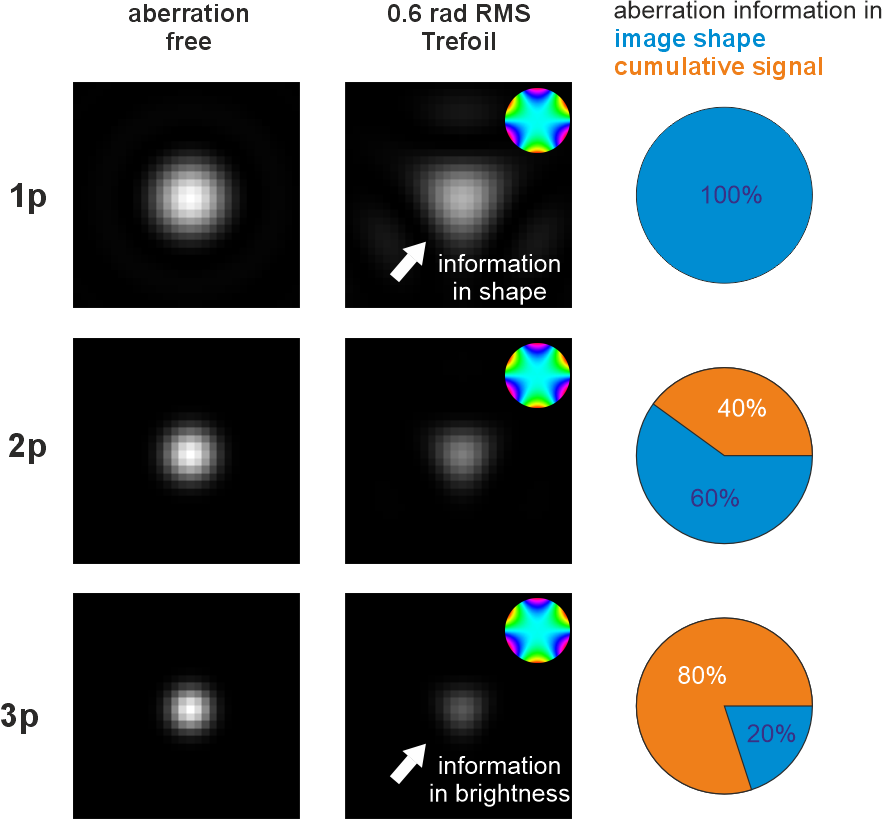}
    \caption{\textbf{Distribution of aberration information between image shape and cumulative signal for one-, two- and three-photon (1p, 2p, 3p) excitation fluorescence imaging.}
    Left: images of an in-focus point emitter without aberration. Center: the same emitter with 0.6\,rad RMS of trefoil aberration (pupil phase shown as inset). In linear (1p) imaging, the aberration only redistributes the detected photons, whereas with increasing order of the nonlinearity, it predominantly reduces the total brightness. Right: fractions of the aberration information contained in the image shape ($\eta_{\mathrm{shape}}$, blue) and in the cumulative signal ($\eta_{\mathrm{count}}$, orange), calculated with Eqs.~\ref{Eq:eta_shape} and~\ref{Eq:eta_count} for 19 aberration-biased test images (Zernike defocus to second spherical, Noll indexing) with bias magnitudes of 0.5\,rad RMS.}
    \label{fig:FI_nonlinearity}
\end{figure}

\section{Information distribution for extended objects, background and finite aberrations}
\label{SI-sec:FI_count_shape}

The examples in Supplementary Note~\ref{SI-sec:FIM} considered a single, in-focus point emitter without background, imaged in a sufficiently large window. This simple scenario was chosen for didactical reasons.
In general, however, the situation is more complex and many parameters influence how aberration information is distributed between image shape and photon count.
To assess how this distribution changes under more realistic conditions, we extended our simulations to include objects of different size and to include different signal-to-background ratios (SBR), defined as the ratio of peak signal to a constant background level.

We simulated point-scanning $n$-photon imaging, in which the image is the object convolved with the $n$-photon PSF $h^n$. All $n$-photon PSFs are computed from the same scalar focal field of a water-immersion objective with NA~1.0, so that the comparison isolates the effect of the nonlinearity. Object sizes are given in units of the excitation wavelength $\lambda$ (in vacuum); since aberrations are given in radians, the results do not depend on the actual wavelength. The objects are uniformly labeled cuboids with a square cross-section whose lateral and axial extent are scaled together with the aspect ratio of the one-photon PSF (FWHM $0.51\,\lambda$ laterally and $1.93\,\lambda$ axially), i.e.\ the axial extent is 3.75 times the lateral one. The lateral size ranges from a point emitter to $4.1\,\lambda$ (axial extent $15.4\,\lambda$), corresponding to $5.3 \times 5.3 \times 20$\,\textmu m$^3$ for a three-photon excitation wavelength of 1300\,nm. The analyzed image window comprises the object plus a margin of one PSF FWHM on each side. Each measurement consists of 16 images in which the Zernike modes Noll 4--11 are biased by $\pm 0.5$\,rad. The Fisher information is evaluated around a random aberration offset of 0.5\,rad RMS, distributed randomly over all modes, and averaged over four such offsets. 

In contrast to Supplementary Note~\ref{SI-sec:FIM}, the brightness $C$ and the background are treated as unknown. They are common to all images of a measurement and are appended as nuisance parameters to the parameter vector. The information on the aberrations is then given by the Schur complement $A - B\,D^{-1}B^{\mathsf T}$ of the Fisher information matrix, where $A$, $D$ and $B$ denote the aberration block, the nuisance block and the mixed block, respectively. The Schur complement is computed separately for $F$, $F^{\mathrm{shape}}$ and $F^{\mathrm{count}}$. Because it is superadditive, the reduced shape and count contributions no longer add up exactly to the reduced total information; in all cases shown, $\eta_{\mathrm{shape}} + \eta_{\mathrm{count}}$ lies between 95 and 100\,\%. We therefore report the count share $\eta_{\mathrm{count}}/(\eta_{\mathrm{count}} + \eta_{\mathrm{shape}})$, with $\eta_{\mathrm{count}}$ and $\eta_{\mathrm{shape}}$ from Eqs.~\ref{Eq:eta_count} and~\ref{Eq:eta_shape}. The results are summarized in Supplementary Fig.~\ref{fig:FI_count_shape}.

For linear excitation ($n = 1$), the count share of the information remains small, between about 5 and 15\,\%, over the entire parameter range (Supplementary Fig.~\ref{fig:FI_count_shape}a). That the count share is not exactly zero, in contrast to the analysis in Supplementary Note~\ref{SI-sec:FIM}, is a consequence of the finite size of the image window. Aberrations broaden the PSF and scatter part of the signal photons into its wings, and a fraction of these photons falls outside the window considered. The detected total signal $\Lambda$ therefore decreases slightly with increasing aberration, even for linear excitation, which gives rise to a small count contribution. With increasing order of the nonlinearity, the count share grows. For two-photon excitation ($n = 2$), it ranges from about 13 to 58\,\% and exceeds 50\,\% only for objects larger than about $2.6\,\lambda$ (black contour in panel b). For three-photon excitation ($n = 3$), it ranges from about 13 to 83\,\% (panel c). For point-like objects at low SBR (SBR~$\le 5$), it amounts to only 13--21\,\%, and counts dominate only at SBR~$\gtrsim 100$. For an object of $2.1\,\lambda$, counts dominate already at SBR~$\approx 2$, and for objects larger than about $2.6\,\lambda$ at all SBRs considered. The count share therefore depends strongly on the sample and imaging conditions, but it increases with the order of the nonlinearity throughout.

For a fixed object size and SBR (lateral object size $2.1\,\lambda$, SBR = 5, boxed in panels a--c), the count share decreases for all $n$ when the bias is applied on top of an increasing aberration offset (panel d). For $n = 3$, it drops from 69\,\% without offset to 47\,\% at an offset of 1\,rad RMS. At the same time, the total Fisher information per detected signal photon is highest for $n = 3$ and about 20 times higher than for $n = 1$ in the aberration-free case, but it decreases with increasing aberration offset, to about 7 times the value for $n = 1$ at 1\,rad RMS (panel e). The information advantage of nonlinear excitation is therefore largest close to the corrected state.

Finally, we compared two measurement modalities for a simulated neuron (soma of 20\,\textmu m diameter with an unlabeled nucleus and branching dendrites) at SBR = 10 and an excitation wavelength of 1300\,nm (panel f): a full, scanned image, from which both shape and count information can be extracted, and a single focus parked at a fixed position inside the labeled cytoplasm of the soma (pink cross), for which only the photon count is recorded. This situation resembles our approach for 3P imaging, where we also park a set of foci inside bright object regions during the aberration measurement.   
The same bias set, aberration offset and nuisance treatment as above were used. For linear excitation, the parked focus provides about 60 times less information per detected signal photon than the scanned image, as aberrations barely change the total signal. For $n = 2$, this ratio drops to about 1.7, and for $n = 3$ to about 1.1 (panels g, h). In three-photon microscopy, recording the integrated signal from a parked focus thus yields almost the same aberration information per detected signal photon as acquiring a full image. Per detected photon, including background, the parked focus is even more efficient, since its photons are mostly signal (82\,\% compared to 27\,\% for the scanned image), and the measurement is much faster. This supports the image-free, parallelized wavefront-sensing scheme presented in the main text, provided that the foci are located in labeled material.

\begin{figure}[H]
    \centering
    \includegraphics[width=\textwidth]{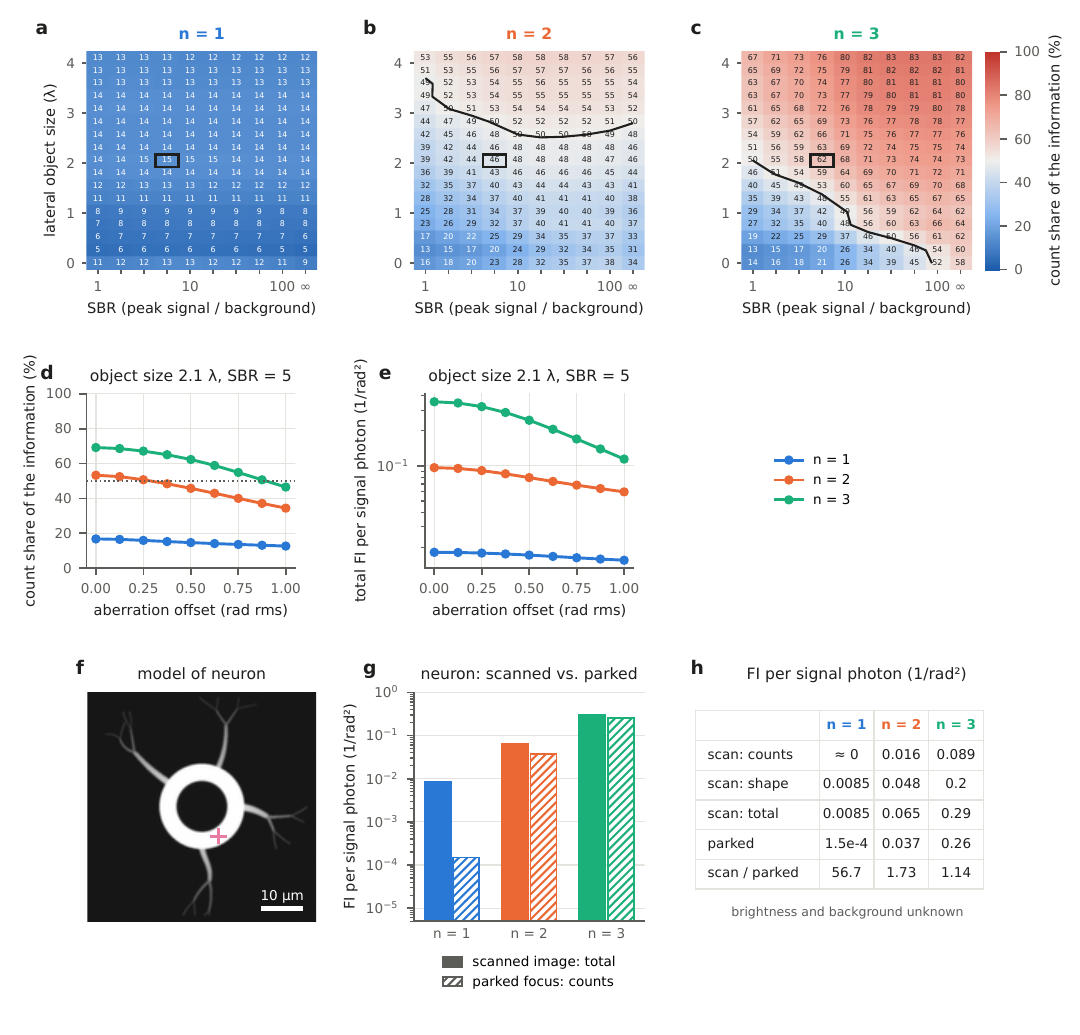}
    \caption{\textbf{Distribution of aberration information between photon count and image shape for extended objects, background and finite aberrations.}
    All calculations: 16 images with Zernike modes Noll 4--11 biased by $\pm 0.5$\,rad; object brightness and background unknown.
    (a--c) Count share of the aberration information, $\eta_{\mathrm{count}}/(\eta_{\mathrm{count}}+\eta_{\mathrm{shape}})$ in \%, as a function of the signal-to-background ratio (SBR, peak signal over background) and the lateral object size in units of the excitation wavelength $\lambda$ (uniformly labeled cuboid with the aspect ratio of the PSF, axial extent 3.75 times the lateral one; water immersion, NA~1.0) for (a) linear ($n = 1$), (b) two-photon ($n = 2$) and (c) three-photon ($n = 3$) excitation, at a random aberration offset of 0.5\,rad RMS. Black lines mark a count share of 50\,\%. The boxed cells mark the parameters used in (d) and (e).
    (d) Count share and (e) total Fisher information per detected signal photon as a function of the RMS of a random aberration offset, for a lateral object size of $2.1\,\lambda$ and SBR = 5. The dotted line in (d) marks 50\,\%.
    (f) Simulated three-photon image of a neuron model at SBR = 10 and 1300\,nm excitation. The pink cross marks the position of the parked focus. Scale bar: 10\,\textmu m.
    (g) Fisher information per detected signal photon for a scanned image (total information, solid bars) and for a parked focus, where only the photon count is recorded (hatched bars), for $n = 1$, 2 and 3, at a random aberration offset of 0.5\,rad RMS.
    (h) Values underlying (g), including the shape and count contributions of the scanned image and the ratio between scanned and parked measurements.}
    \label{fig:FI_count_shape}
\end{figure}

\section{Vectorial PSF model}
\label{SI-sec:PSF Model}

Our PSF calculations follow the vectorial PSF model of Axelrod~\cite{Axelrod2012},
which computes a 2D molecule image from the following parameters: the mean emission
vacuum wavelength $\lambda_{\mathrm{em}}$; the refractive indices of the buffer
solution, coverglass, and an optional transparent layer deposited on the coverslip,
collected in a vector $\mathbf{RI}$; the thickness $d_{\mathrm{layer}}$ of that
optional layer; the axial distance $z$ of the molecule from the coverslip; the
molecular dipole orientation $(\phi, \theta)$; and the effective pixel size $P$ of
the simulated focal plane grid. We extend the original model by incorporating a
signal level $s$, a background level $\mathrm{BG}$, a defocus parameter $\Gamma$
describing the relative axial position of the objective with respect to the
coverslip, and an aberration vector $\mathbf{a}$ containing the mode
amplitudes that model phase aberrations in the objective pupil. We use either the classic
Zernike Noll single-indexing basis or the AO instrument DPP Eigenbasis (Supplementary Note~\ref{SI-sec:Calibration of the DPP}).

Since fluorescent labels in aqueous solution at room temperature are fast rotational
diffusers that sample all dipole orientations within a single camera exposure, we
compute three PSFs for mutually orthogonal emission dipole orientations and sum
their intensities to obtain the effective image of a single isotropic emitter.

To account for the integrating nature of physical camera pixels---which collect
photoelectrons over their full square area, whereas the model evaluates intensities
at discrete point locations---we compute the PSF at a finer spatial sampling than
the camera pixel size and subsequently bin adjacent pixels into super-pixels
matching the physical pixel size. Binning of $2\times 2$ sub-pixels is found to be
sufficient for our effective pixel size of $P = 108.3$\,nm.

Finally, we convolve the image model with a Gaussian kernel with standard deviation
of \( \sigma = 50 \) nm, to account for additional blurring caused by mechanical
vibrations and charge spreading in sCMOS sensors~\cite{Ortkrass2024}.

\section{Model-based phase retrieval algorithm}
\label{SI-sec:retrieval}


In order to jointly solve for the individual molecule positions and global phase aberrations we use the Levenberg--Marquardt algorithm (LMA). As a number of molecules in the range of $\sim 10$--$100$ are necessary for a stable estimation of the wavefront, we exploit the sparsity of the given problem in order to reduce the memory footprint. The sparsity can be attributed to the fact that the individual molecule locations are mutually independent such that the Jacobian of the system is highly sparse. Compared to optimization methods such as Nesterov accelerated gradient descent or L-BFGS we found the LMA to be superior in terms of convergence as well as robustness. 
At every solution of the linear system the damping parameter $\lambda$ is adjusted according to the gain ratio $r = (LL(p) - LL(p + d)) / (-g^T d + 0.5d^TJ^TWJd)$, which is a measure of the agreement between actual and predicted reduction~\cite{Gavin2019TheLA}. If the gain ratio fails to pass a manually set threshold $\epsilon_r\approx0.4$ the damping is increased by a factor of $5$, otherwise the step is accepted and the damping reduced $1.5$-fold. For retrieving 59 Zernike coefficients from 5 phase biases with 10 images each, a single iteration of the algorithm runs in 200 ms on a Nvidia RTX 4090 GPU. Convergence is typically reached in 50 iterations. 


\section{Choice of phase-diversity biases}
\label{SI-sec:biases}

\begin{figure}[H]
    \centering
    \includegraphics[width=1.\textwidth]{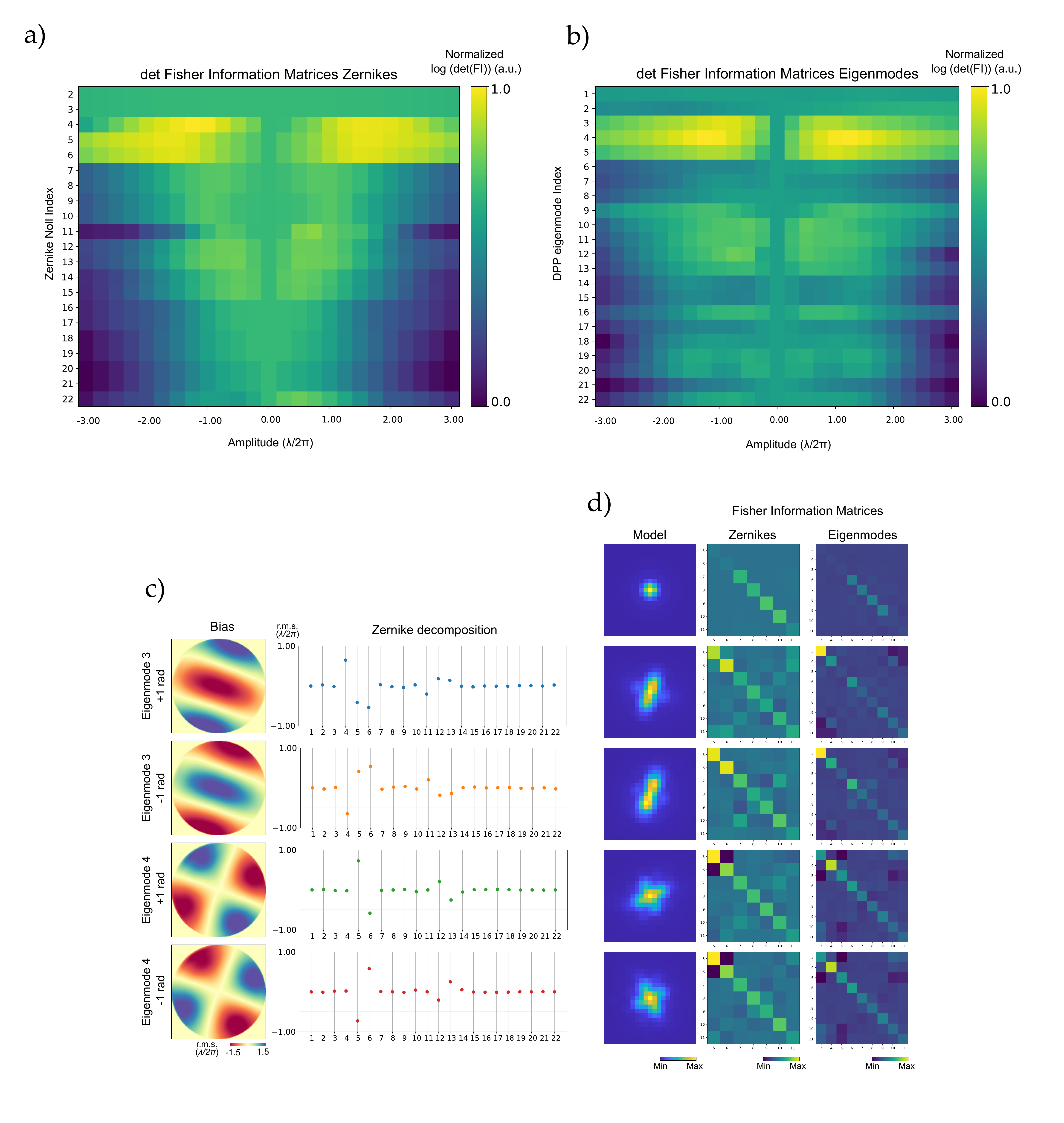}
    \caption{\textbf{Phase-diversity bias selection via Fisher information maximization.}
    (a,b) Normalized $\log\det(\mathbf{FI})$ as a function of bias amplitude
    ($\lambda/2\pi$) ($-3$\,rad, $+3$\,rad) for (a) Zernike modes Noll\,2--22 and (b) DPP eigenmodes 1--22,
    quantifying the information content on target aberration modes (Noll\,5--11 for (a), eigenmodes\,3--11 for (b)).
    (c) The four selected bias phases (eigenmodes 3 and 4 at $\pm 1$\,rad):
    phase pattern (left) with its respective Zernike decomposition (right).
    (d) PSF model (left) and Fisher information matrices in the Zernike (center) and
    eigenmode (right) bases for each of the four biases. The molecule images are
    calculated according to the model outlined in Supplementary Note~\ref{SI-sec:PSF Model} with SBR = 50 (5000 signal photons and
    100 background photons per pixel).}
    \label{fig:phase_diversity}
\end{figure}

The success of the phase-diversity-based wavefront retrieval algorithm can be
critically improved with the right choice of applied biases. To select them in a
principled way, we
modeled a focused fluorescent molecule in water and maximized the determinant of
the Fisher information matrix, $\det(\mathbf{FI}_{\mathrm{tot}})$, with respect
to the target aberration mode amplitudes $a_p$ that are corrected by the AO device.
The total Fisher information matrix
is the sum of the Fisher information matrices across all $N_B$ biased PSFs,
\begin{equation}
    \mathrm{FI}_{\mathrm{tot},p,q} = \sum_{k=1}^{N_B} \mathrm{FI}_{p,q}(k) =
    \sum_{k=1}^{N_B} \sum_{i=1}^{N_i}
    \left( \frac{1}{h_{i}(k)}
    \frac{\partial h_{i}(k)}{\partial a_p}
    \frac{\partial h_{i}(k)}{\partial a_q} \right),
    \label{eq:FI}
\end{equation}
where $h_{i}(k)$ is the expected number of detected photons in pixel $(i)$
of the $k$-th biased PSF, and $a_p$, $a_q$ are the amplitudes of the aberration
modes at indices $p, q \in \{5, \ldots, 11\}$ in the Zernike basis (Supplementary Fig.~\ref{fig:phase_diversity}a) or
$p, q \in \{3, \ldots, 11\}$ in the DPP eigenbasis (Supplementary Fig.~\ref{fig:phase_diversity}b).
Maximizing $\det(\mathbf{FI}_{\mathrm{tot}})$ ensures that the selected biases
jointly provide the most complete and independent information on each target
aberration mode.

The analysis has been performed using the PSF model described in Supplementary Note~\ref{SI-sec:PSF Model}
with a SBR value of 50 (5000 signal photons and 100 background photons per pixel). $\det(\mathbf{FI})$
is evaluated as a function of bias mode and amplitude, for both
the Zernike (Noll\,2--22) and DPP eigenmode (1--22) bases over $\pm 3$\,rad. In the Zernike basis,
low-order modes---in particular defocus and astigmatism (Noll\,4--6)---consistently
yield the highest information content, while tip and tilt (Noll\,2--3) add zero
information with respect to the reference (0 rad),
as lateral PSF shifts carry no shape information. A secondary local
maximum is observed around Noll\,11--13. Similarly, in the eigenmode basis, modes 1 and 2
carry negligible information, while modes 3--5 emerge as the strongest
candidates for phase biases. Based on this analysis, we selected eigenmodes 3 and
4 applied at $\pm 1$\,rad as the four phase biases
(Supplementary Fig.~\ref{fig:phase_diversity}c), which are linear combinations of
Zernike modes Noll\,4--6 and 11--13. Beyond maximizing the information content with respect to $a_p$,
these biases introduce the PSF axial asymmetry necessary for robust retrieval of axial
molecule positions. The amplitude of $\pm 1$\,rad is chosen as a trade-off between
maximizing $\det(\mathbf{FI}_{\mathrm{tot}})$ and maintaining a sufficient
signal-to-noise ratio in the acquired images. The resulting Fisher information
matrices in both bases, shown in Supplementary Fig.~\ref{fig:phase_diversity}d, exhibit a
near-diagonal structure, confirming that the selected biases provide largely
independent information on each target mode.

\section{Simulation of the REALM (3N) benchmark}
\label{SI-sec:3N simulations}

To benchmark the proposed phase-diversity approach, we compared it with REALM (Robust and Effective Adaptive Optics in Localization Microscopy), an indirect modal wavefront-sensing method that corrects aberrations sequentially by maximizing a scalar
image-quality metric~\cite{Siemons2021REALM}.

\paragraph{REALM metric}

For each single-molecule image, REALM evaluates a sharpness metric in Fourier space. 
The metric is defined as
\begin{equation}
M = -
\frac{
\sum_{\boldsymbol{k}} c_{\boldsymbol{k}}
\left|I_{\boldsymbol{k}}\right|
\left| 1 - \mathrm{OTF}_{\boldsymbol{k}} \right|^{\gamma}  \mathrm{OTF}_{\boldsymbol{k}}
}{
\sum_{\boldsymbol{k}} c_{\boldsymbol{k}}
\left|I_{\boldsymbol{k}}\right|
},
\label{eq:realm_metric}
\end{equation}
where \(I_{\boldsymbol{k}}\) is the Fourier transform of the measured image, \(\mathrm{OTF}_{\boldsymbol{k}}\) is the optical transfer function, and \(c_{\boldsymbol{k}}\) is a circular frequency mask that suppresses spatial frequencies beyond \( \mathrm{NA} / \lambda\). The exponent \(\gamma = 1.3\) was chosen empirically to emphasize intermediate spatial frequencies, where aberrations have the strongest effect on the modulation transfer function~\cite{Siemons2021REALM}.

Because aberrations broaden the PSF and attenuate or distort intermediate spatial frequencies, maximizing \(M\) provides an indirect estimate of the wavefront correction. This metric is particularly suitable for SMLM data because it is less sensitive to fluctuations in the total number of detected photons than intensity-based metrics. Such fluctuations arise from stochastic fluorophore blinking, Poisson photon detection, photobleaching, excitation inhomogeneity, and variations in emitter dipole orientation.

\paragraph{3N correction protocol}
The aberration was represented as a linear combination of Zernike modes with Noll indices \(5\) to \(45\), where the first 17 modes were correctable (Noll 5 to 21). Piston, tip, tilt, and defocus were excluded because they do not degrade image quality.

For each Zernike mode, REALM applies a sequence of known phase biases and evaluates the metric response. In this implementation, we followed the protocol described in~\cite{Siemons2021REALM}, using nine bias amplitudes spanning \(\pm2\) rad in steps of 0.5 rad. For each bias amplitude we utilized \(5\), \(10\) and \(13\) single-molecule images acquired per bias. In contrast to~\cite{Siemons2021REALM}, we used a maximum bias amplitude of \(2\) rad instead of \(1\) rad, while keeping the same number of bias. This increased the convergence stability, especially at large aberration magnitudes. 

The use of \(5\), \(10\) and \(13\) images per bias amplitude reduces the influence of stochastic fluctuations in the metric value caused by photon noise and blinking statistics. Averaging the metric over multiple independently generated single-molecule images therefore provides a more stable estimate of the metric response for each applied bias. The resulting metric values were fitted to determine the correction coefficient for the corresponding Zernike mode. The fitted correction was applied before the next mode was scanned, following the sequential structure of the 3N algorithm.

\paragraph{Simulation procedure}
For each independently generated random aberration, six successive REALM correction rounds were performed. Each round started from the residual aberration remaining after the preceding round. The residual aberration was quantified as the root-mean-square (RMS) error between the retrieved and ground-truth Zernike coefficients, after excluding piston, tip, tilt, and defocus.

The simulations used synthetic SMLM images generated from a three-dimensional helical structure with a radius of 80 nm and an axial extent of 350 nm. The structure contained eight equally spaced molecules with an axial separation of 50 nm. In each frame, molecules emitted independently and stochastically, mimicking the blinking behavior of dSTORM fluorophores. The sample was assumed to be immersed in water and mounted on a glass coverslip. Simulations used an objective with NA \(=1.5\), an effective pixel size of
100 nm, and an emission wavelength of 670 nm.

Random aberrations with RMS amplitudes of 1.0 and 1.5 rad were generated as linear combinations of the 5-45 Zernike modes, which are progressively halved in magnitude with increasing radial order, and modes 5-21 were corrected. To reproduce the photon-count distribution of dSTORM blinking events, the number of detected photons per molecule was sampled from a Gamma distribution. A constant background of 20 photons per pixel was assumed.

\paragraph{Performance evaluation}
For each combination of initial aberration magnitude and signal level, \(30\) independent runs were performed. Each bar reports the mean residual RMS aberration error after 6 iterations, where the error stagnated. 
Because REALM corrects aberration modes sequentially, the number of images required to reach a given residual error depends on the initial aberration magnitude and the number of correction rounds required.


The simulation parameters are summarized in Supplementary Table~\ref{SI-tab:sim-SMLM}.


\begin{table}[H]
    \centering
    \caption{\textbf{Parameters of the SMLM simulations.}}
    \label{SI-tab:sim-SMLM}
    \begin{tabular}{@{}ll@{}}
        \toprule
        \textbf{Parameter} & \textbf{Value} \\
        \midrule
        Numerical aperture & 1.5 \\
        Emission wavelength & 670\,nm \\
        Refractive indices (sample / coverslip) & 1.33 / 1.52 \\
        Effective pixel size & 100\,nm \\
        Nominal focal plane above coverslip & 300\,nm \\
        Test structure & helix, radius 80\,nm, 8 molecules, $z = 0$--350\,nm \\
        Aberrations & Zernike Noll 5--45, 1.0 / 1.5\,rad RMS\\
 Aberrations (correctable)&Zernike Noll 5--21\\
        Photon distribution & $\mathrm{Gamma}(k=3,\ \theta=\mu/3)$ \\
 Mean signal&1000, 2500, 5000\\
        Background & 20 photons per pixel \\
        Camera QE / read noise & 75\,\% / 0.7\,e$^-$ per pixel \\
        PD biases & Zernike defocus and astigmatism at $\pm1$\,rad, plus unbiased image \\
        Independent runs per condition & 30 \\
        \bottomrule
    \end{tabular}
\end{table}

\section{Calibration of the deformable phase plate}
\label{SI-sec:Calibration of the DPP}

\begin{figure}[H]
    \centering
    \includegraphics[width=.5\textwidth]{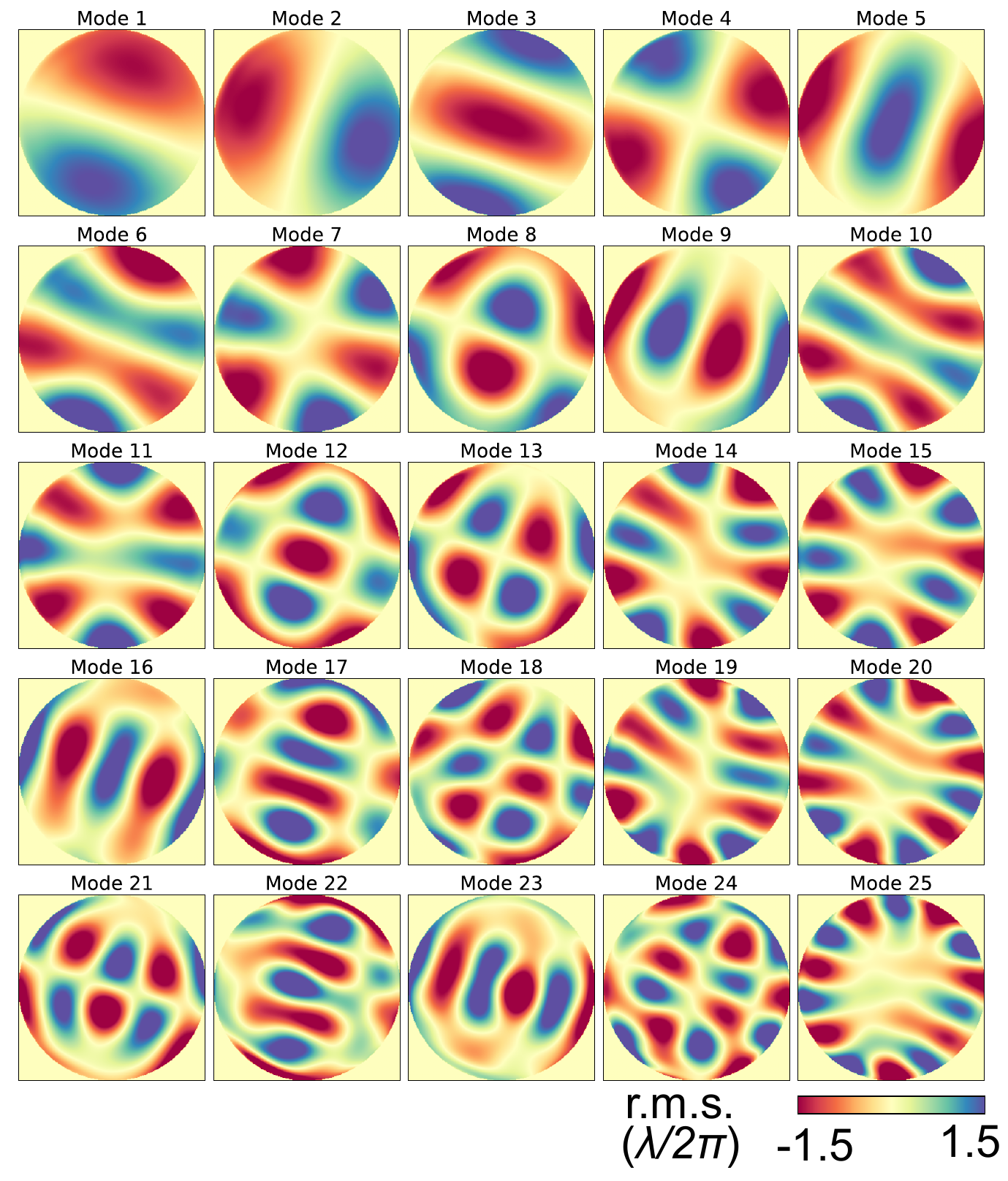}
    \caption{\textbf{DPP eigenmodes 1--25.}
    The first 25 eigenmodes of the deformable phase plate (DPP), obtained from a
    singular value decomposition of the system's influence matrix. Each mode represents
    an orthogonal phase pattern that the DPP can independently address.
    Unlike Zernike polynomials, these
    eigenmodes are not ordered by spatial frequency but by the DPP's ability to reproduce
    them; lower-index modes are shaped with higher fidelity, as confirmed by the purity
    analysis in Supplementary Fig.~\ref{fig:DPP_calibration}.}
    \label{fig:eigenbasis}
\end{figure}

\begin{figure}[H]
    \centering
    \includegraphics[width=1\textwidth]{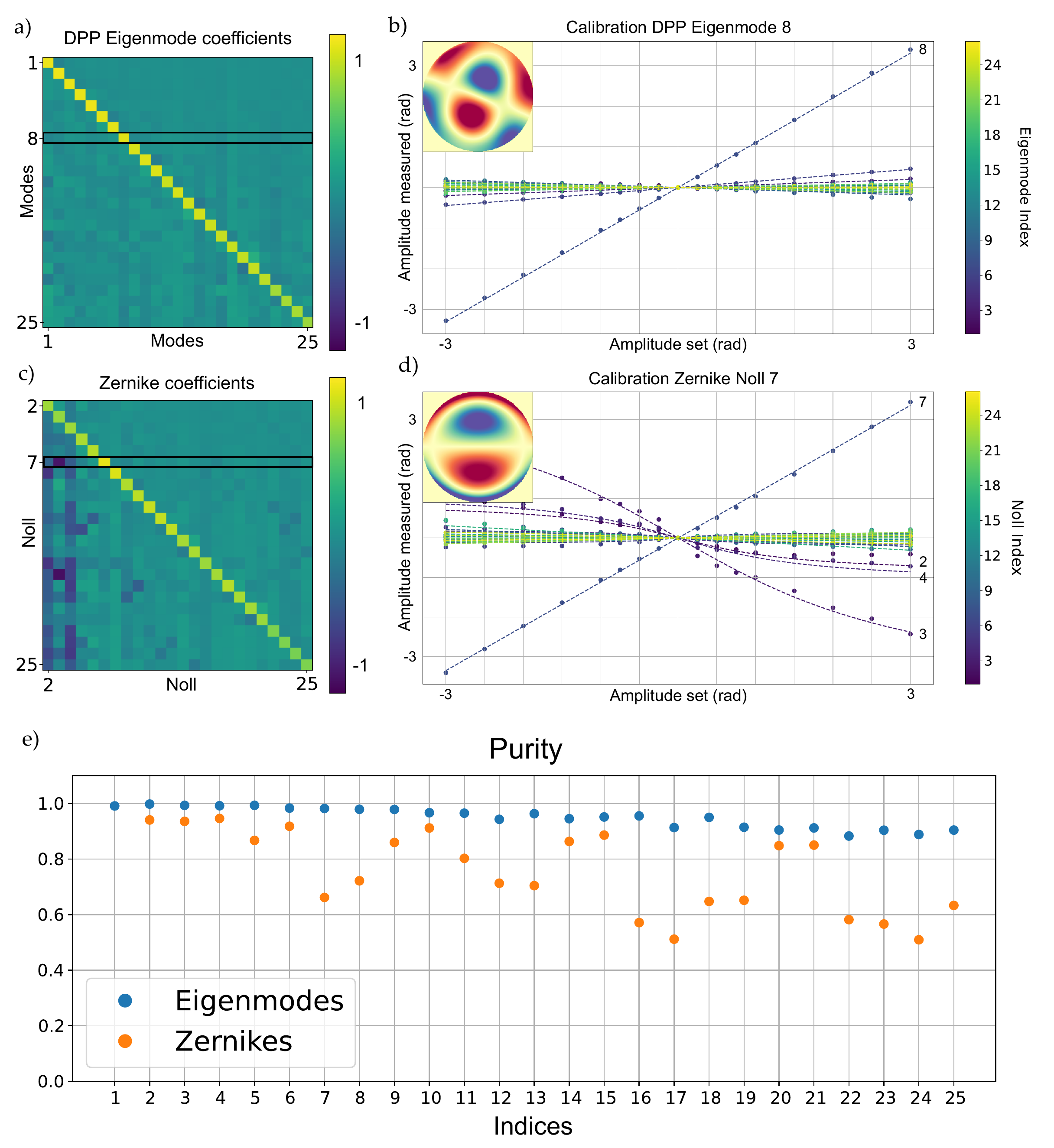}
    \caption{\textbf{Calibration of the DPP: eigenmodes vs.\ Zernike modes.}
    Phase amplitudes from $-3$ to $+3$\,rad are applied to each mode individually;
    the resulting phase is measured and decomposed into either the DPP eigenbasis (a--b)
    or the Zernike basis (c--d). An ideal AO system yields a perfectly diagonal
    correlation matrix (zero cross-coupling).
    (a)~Near-diagonal correlation matrix for the eigenbasis, confirming low cross-coupling.
    (b)~Linear calibration curve for eigenmode~8 with negligible excitation of other modes.
    (c)~Significant off-diagonal cross-correlations for the Zernike basis.
    (d)~Strong coupling to neighbouring modes for Zernike Noll~7.
    (e)~Purity $\mathcal{P}_i = a_i/\|\mathbf{a}\|$ vs.\ mode index.
    Eigenmodes (blue) consistently reach $\mathcal{P}_i\approx1$;
    Zernike modes (orange) show substantially lower and more variable purity,
    especially at higher orders. (1\,rad\,@\,630\,nm\,$=$\,0.1~\textmu m OPD.)}
    \label{fig:DPP_calibration}
\end{figure}

To derive the influence matrix $\boldsymbol{B}$ that maps the squared actuator voltages to the modal coefficients representing the applied phase modulation, we measured the influence of each actuator
in an interferometric configuration with a 630\,nm laser. The influence matrix
was calculated from the obtained influence functions $X_\mathrm{IF}$,
which were decomposed into a set of orthogonal modes $X$~\cite{Rajaeipour:19}.
To evaluate the DPP performance, we applied each mode $X^{(k)}\in X$ individually
with phase amplitudes ranging from $-3$ to $+3$\,rad and measured the resulting
wavefront interferometrically. We assessed two modal bases: the Zernike basis,
commonly used to describe aberrations, and the orthogonalized DPP eigenbasis
(Supplementary Fig.~\ref{fig:eigenbasis}), computed directly from the influence functions.
Arranging the $N_\mathrm{act}=63$ influence functions as rows of
$M \in \mathbb{R}^{N_\mathrm{act} \times N_\mathrm{pix}}$, the singular value
decomposition (SVD)
\begin{equation}
    M = U \Sigma V^T
\end{equation}
yields the eigenbasis $X_\mathrm{Eigen} = V^T$, whose rows are the orthonormal
modes the DPP can reliably shape. The quality of modal addressing was quantified by the orthogonality
$\langle X^{(k)},X^{(l)}\rangle$ between shaped modes, and the purity
\begin{equation}
    \mathcal{P}_i = \frac{|a_i|}{\|\mathbf{a}\|} \in [0,1],
\end{equation}
where $a_i$ is the amplitude of the applied mode $i$ and $\|\mathbf{a}\|$ is the
norm of all measured mode amplitudes. Impure or non-orthogonal
modes are detrimental for aberration compensation, since correcting one mode would
inadvertently excite others. The results (Supplementary Fig.~\ref{fig:DPP_calibration})
demonstrate that the eigenbasis produces a near-diagonal correlation matrix with
purity $\mathcal{P}_i\approx1$ across the first 25 modes, whereas the Zernike basis
exhibits significant off-diagonal cross-coupling and substantially lower purity,
particularly for higher-order modes (e.g., Noll~7 couples strongly into modes~2,
3, and~4). The eigenbasis was therefore used as the basis for the phase diversity
protocol. 

We used the obtained influence matrix to derive the control vector $\mathbf{c}$, whose entries are the squared actuator voltages, for a target phase with coefficients $\mathbf a_\mathrm{tar}$, by solving the constrained optimal-control problem (OCP)~\cite{Rajaeipour:19}
\begin{equation}
\boldsymbol{c}_{\mathrm{opt}}
=
\arg\min_{\boldsymbol{c}}
\left\|
\boldsymbol{a}_{\mathrm{tar}} - \boldsymbol{B}\boldsymbol{c}
\right\|_2^2,
\qquad
0 \le c_k \le V_{\max}^2,
\label{eq:ocp}
\end{equation}
where $V_{\max}=300$\,V is the maximum drive voltage.  The constraints ensure that the calculated actuator voltages remain physically realizable.

\section{Derivation of shift-free orthogonal weighted Bessel modes}
\label{SI-sec:MP modeset}

Our three-photon microscope is operated with underfilled Gaussian illumination $\mathcal{G}_\beta$. The underfilling ratio $\beta$, defined as the ratio of the $1/e^2$ radius of the Gaussian beam to the radius of the objective back aperture, is $\beta = 0.86$. As Zernike modes lose their orthogonality under such Gaussian illumination, we used weighted-Bessel modes~\cite{hu2026depth}, which are orthogonal with respect to the Gaussian-weighted pupil, as the starting basis $\mathbf{X}$ (Noll indices 1--22, $N_\mathrm{modes}=22$).

\begin{figure}[H]
    \centering
    \includegraphics[width=\textwidth]{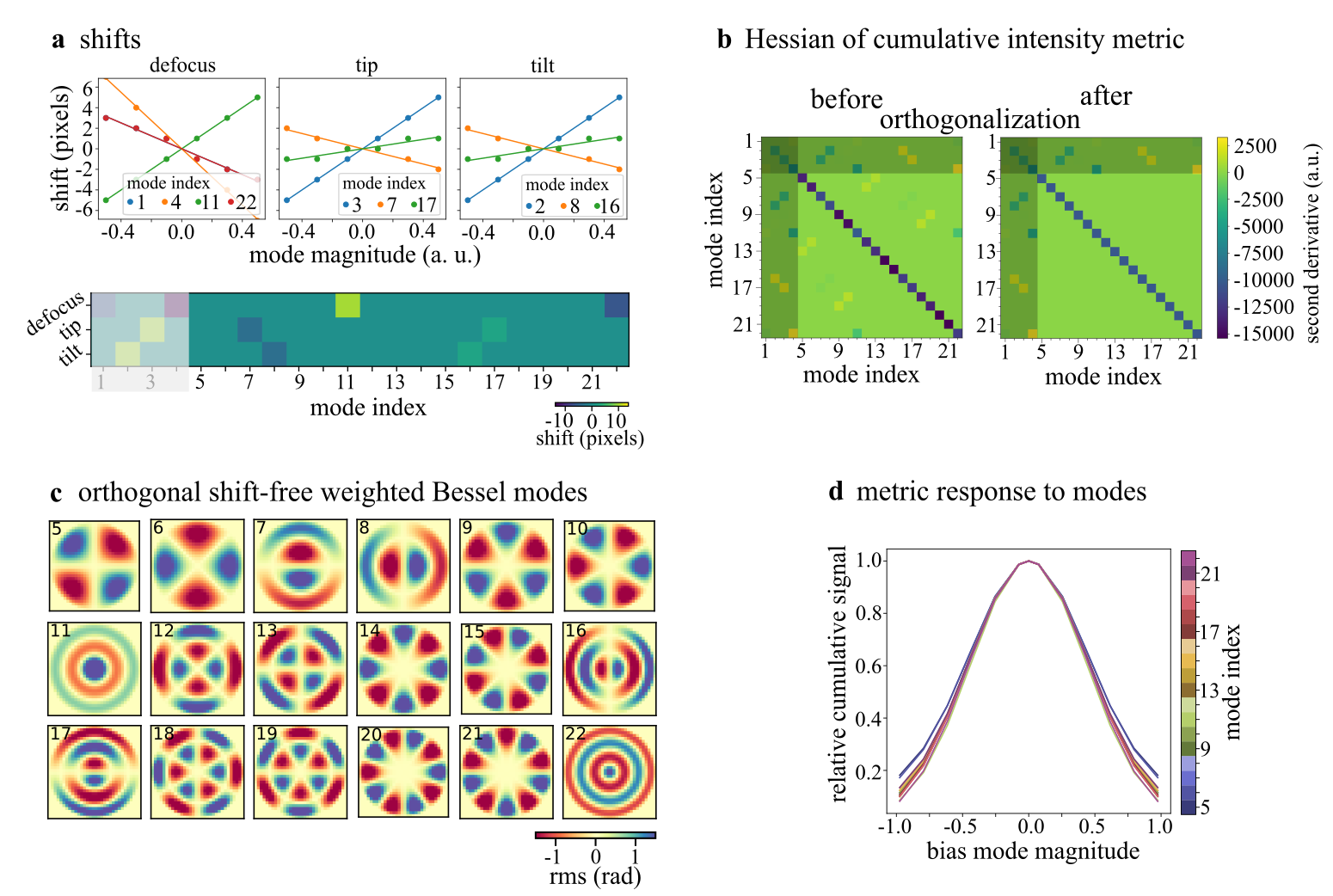}
    \caption{\textbf{Shift-free orthogonalised weighted Bessel modes.} (a) Measurement of the shift matrix $\mathbf{M}$. The shift in axial (defocus) and lateral (tip, tilt) direction is obtained from a cross-correlation of the aberrated PSF with the ideal PSF. The shift values are collected in the shift matrix. (b) Hessian of the cumulative intensity metric with respect to the individual modes. Diagonal elements represent the sensitivity of the metric to the individual modes. Off-diagonal elements indicate mode coupling, which can lead to inefficient correction. (c) Set of shift-free orthogonal weighted Bessel modes. The number in the top left corner represents the index assigned to the mode, which follows the noll indexing scheme. (d) Simulated response of the metric to the individual modes. Shown is the drop in the total focus intensity as a function of the aberration magnitude for each of the derived shift-free weighted Bessel modes.}
    \label{fig:MP modeset}
\end{figure}

Even with this basis, several modes still displace the focus in addition to changing its shape. Such shifts change the region from which signal is collected during correction, bias the optimization metric, and waste phase stroke. We therefore removed the shift components following Ref.~\cite{thayil_self_2011}. The shifts were determined numerically using a scalar model of the 3D three-photon PSF ($\lambda = 1300$\,nm, NA $= 0.95$, $n = 1.33$, $\beta = 0.86$), in which the aberrations enter as a phase $\phi=\sum_i a_i X_i$ in the pupil plane. We applied each mode at several amplitudes, measured the resulting focal displacement by 3D cross-correlation with the unaberrated PSF, and fitted the slopes to obtain the $3\times N_\mathrm{modes}$ shift matrix $\mathbf M$ (Fig.~\ref{fig:MP modeset}a). The shift-free modes $\tilde{\mathbf{X}}$ were obtained from the starting basis with the projector $\mathbf I - \mathbf M^{+}\mathbf M$, where $\mathbf M^{+}$ is the pseudo-inverse of $\mathbf{M}$, and normalized to unit RMS under the Gaussian-weighted inner product. Piston, tip, tilt and defocus were excluded from shift correction. We denote the coefficients of the aberration phase in this basis by $\tilde{\mathbf a}$, i.e.\ $\phi=\sum_i \tilde a_i \tilde X_i$.

The shift-free modes are no longer orthogonal with respect to the optimization metric $\mathcal{M}(\tilde{\mathbf a})$, which in our case is the three-photon signal integrated over the focal volume. To restore orthogonality, and thus allow efficient correction of each mode independently, we sought a set of modes for which the Hessian $\mathbf H = \nabla^2 \mathcal{M}|_{\tilde{\mathbf a} = 0}$ is diagonal. We computed $\mathbf H$ with JAX and transformed the shift-free modes symmetrically with $\mathbf T = \mathbf V |\boldsymbol\Lambda|^{-1/2} \mathbf V^{\mathsf T}$, where $\mathbf H = \mathbf V \boldsymbol\Lambda \mathbf V^{\mathsf T}$ (Fig.~\ref{fig:MP modeset}b). Again piston, tip, tilt and defocus were excluded. Since $\mathcal M$ is maximal for the unaberrated focus, $\mathbf H$ is negative definite, and the transformed Hessian is $\mathbf T^{\mathsf T}\mathbf H\mathbf T = -\mathbf I$. In contrast to the eigenvector rotation used in Ref.~\cite{thayil_self_2011}, this symmetric (L\"owdin) orthogonalization yields the orthogonal set closest to the shift-free modes, so each final mode stays close to its weighted-Bessel counterpart. The resulting modes (Fig.~\ref{fig:MP modeset}c) can therefore be optimized independently and produce negligible residual focal shifts. Finally, all modes were multiplied by a single common factor so that the largest phase value of the set equals $\pi$\,rad at unit amplitude\footnote{The mode coefficients are dimensionless, and one unit does not correspond to a fixed RMS phase.}. Because the factor is the same for every mode, the transformed Hessian stays proportional to the identity, so all modes keep the same metric curvature and thus a similar metric response. To verify that this also holds for increasing mode magnitudes, we simulated the integrated signal of a single aberrated focus for bias amplitudes from $-1.0$ to $1.0$ (Fig.~\ref{fig:MP modeset}d) and found a similar response for all modes.

\section{Choice of focus distribution for parallelized wavefront sensing}
\label{SI-sec:focus distribution}

The focus distribution used for parallelized wavefront sensing was optimized with respect to two criteria: minimizing photobleaching relative to the collected signal, and ensuring stable wavefront sensing convergence. Optimization measurements were performed in a fluorescent plastic calibration slide.

\begin{figure}[H]
    \centering
    \includegraphics[width=\textwidth]{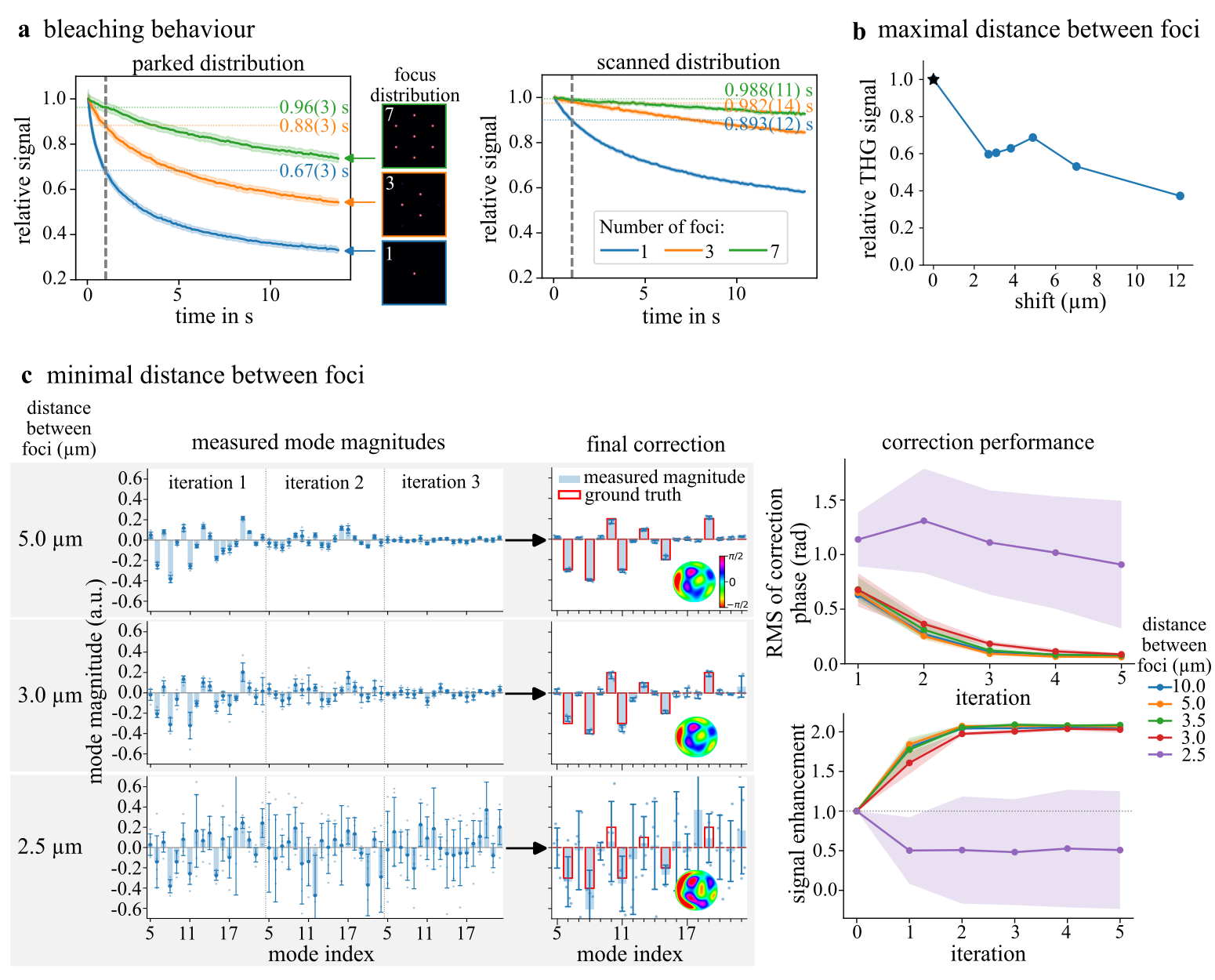}
    \caption{\textbf{Optimizing the focus distribution for parallelized wavefront sensing.} (a) Bleaching behavior vs. number of foci. The cumulative signal from distributions with a single focus, three foci and seven foci inside a fluorescence calibration slide was tracked over time with a sampling rate of 1440 samples per second, which corresponds to the frame rate of the PLM. Shown is the average and corresponding standard deviation over 24 samples. The relative signal drop after 1s is indicated by the dotted lines. The left plot shows the results for a static distribution; the right for a distribution which is continuously scanned over six different focus positions. (b) Effects of large focus shift on three-photon imaging to find maximal viable distance between foci. Six blazed gratings with different grating periods are applied to the PLM. The plot shows the cumulative THG signal measured from a single 4~\textmu m bead for each grating, normalized to the signal without a grating (black star), as a function of the resulting lateral focus shift. (c) Effect of minimal distance between foci on parallelized wavefront sensing. The left part shows the optimal correction bias magnitudes found in each of the first three iterations and the final correction bias magnitudes after all five iterations. The errorbars indicate the average and standard deviation over five repetitions. The red bars show the ground truth aberrations that were selected randomly and applied to the segmented deformable mirror. On the right the correction performance over the iterations is evaluated, by tracking the RMS of the total correction pattern in each iteration and the signal enhancement achieved in each iteration, which is computed from the mean intensity within a region of 50.7~\textmu m $\times$49.2~\textmu m inside the homogeneous calibration slide.}
    \label{fig:focus distribution}
\end{figure}

First, we compared the bleaching behavior of illumination with one, three, and seven simultaneously generated foci (see Fig.~\ref{fig:focus distribution}a). In all cases, the total excitation power was adjusted to yield the similar initial fluorescence signal level, ensuring the detection of the same cumulative intensity. We analyzed the bleaching behavior for a static distribution and a distribution, which was scanned over six focus positions.  Results are shown in Figure~\ref{fig:focus distribution}a.

Both increasing the number of foci and introducing lateral scanning reduced photobleaching for a given cumulative signal level. Thus, in a homogeneous sample a distribution with many foci is favorable to increase the signal flux. However, the total excitation power required to maintain signal levels increases with the number of foci, which can cause tissue damage at the sample surface or in regions where the intensity distributions of closely spaced foci overlap, particularly in sparsely fluorescent biological samples. The optimal focus number therefore balances sensing speed against sample safety constraints. Based on these measurements, we selected seven foci, operated at reduced power relative to the single-focus case and scanned these foci over six lateral position.


The next step was to determine the minimum viable separation between foci. We chose a static focus distribution with seven foci, arranged on a hexagonal grid and varied the distance between the foci from 10~\textmu m to 2.5~\textmu m. For each configuration, we applied known random aberrations using the segmented deformable mirror and analyzed the correction performance of the wavefront sensing scheme, including the mode distribution for the corrections in each iteration and the final correction, and the signal enhancement achieved (Figure~\ref{fig:focus distribution}c). The aberration bias magnitudes were $b \in \{-0.6,\,-0.3,\,0,\,0.3,\,0.6\}$ and five iterations were performed to ensure convergence of the AO algorithm. For each focus distance, the wavefront sensing was repeated five times to analyze the reproducibility.

With decreasing distance between the foci, we observed stronger deviations between the mode distribution found in the individual repetitions, indicated by the increasing errorbars in Figure~\ref{fig:focus distribution}c. Reliable aberration correction was achieved for inter-focus distances down to 3~\textmu m. At 2.5~\textmu m separation the algorithm became unstable, with no consistent correction found across repeated trials. An inter-focus distance greater than 3~\textmu m is therefore required for reliable convergence.

To analyze the upper bound on the distance between the foci, we measured the effects of a grating on the three-photon imaging. We apply six blazed gratings with different grating periods and observed the change in the total third harmonic signal generation (THG) signal collected from a single 4~\textmu m bead as a function of the resulting lateral shift in the image. THG was chosen to exclude bleaching as a source of signal change. Results are shown in Figure~\ref{fig:focus distribution}b. For shifts larger than 5~\textmu m, we observed a drop in the total intensity.
Note that the size of the isoplanatic patch in the sample also adds an upper limit to the optimal focus distance: if the foci span a region larger than the isoplanatic patch, different foci experience different sample aberrations, and no single correction pattern can simultaneously optimize the signal in all of them.  We conclude, the distribution should be kept as compact as possible to avoid a loss of signal and to enable correction within the isoplanatic patch.

Balancing these constraints, a lower bound from coherent interference and an upper bound from the isoplanatic condition, we selected the minimal distance between our foci to be 5.6~\textmu m, which we found ensures stable correction convergence. With a distribution of seven foci, that is scanned over six lateral positions, the foci are distributed within a circular region of 15~\textmu m diameter, which we assume to be within the isoplanatic patch. The hexagonal distribution was chosen to maximize the number of foci within the region without spacing the individual foci to close together.

\bibliographystyle{sn-mathphys-num}
\bibliography{sn-bibliography}